\documentclass[11pt]{article}
\usepackage[T1]{fontenc}
\usepackage[utf8]{inputenc}
\DeclareUnicodeCharacter{2265}{\ensuremath{\geq}}
\DeclareUnicodeCharacter{2264}{\ensuremath{\leq}}
\DeclareUnicodeCharacter{2212}{\ensuremath{-}}
\usepackage[sc]{mathpazo}
\usepackage[letterpaper,margin=1in]{geometry}
\usepackage{microtype}
\usepackage{amsmath,amssymb}
\usepackage{graphicx}
\usepackage{booktabs}
\usepackage{siunitx}
\usepackage{xcolor}
\usepackage[numbers,sort&compress,square]{natbib}
\usepackage[colorlinks=true,linkcolor=black,citecolor=black,urlcolor=blue!50!black]{hyperref}
\usepackage{caption}
\usepackage{float}
\usepackage{adjustbox}
\usepackage{tikz}
\usetikzlibrary{positioning,arrows.meta,calc}
\newcolumntype{L}[1]{>{\raggedright\arraybackslash}p{#1}}
\newcommand{\tbd}[1]{\textcolor{red}{[#1]}}
\newcommand{\EQD}{\mathrm{EQD2}}
\newcommand{\adcunit}{\ensuremath{\times10^{-6}\,\mathrm{mm^2/s}}}
\newcommand{\NdosePatients}{194}
\newcommand{\NfuPatients}{144}
\newcommand{\NfuScans}{241}
\newcommand{\NadcPatients}{60}
\newcommand{\NadcScans}{85}

\newcommand{\GMSyngamma}{0.70 (0.45\text{--}1.01)}

\newcommand{\GMSyncvStatic}{3.8\%}

\newcommand{\PredRidge}{0.06}

\newcommand{\PredPerm}{0.09}

\newcommand{\PredBest}{baseline GTV volume ($\rho=+0.25$, $q=0.19$)}
\newcommand{\ABallBest}{0.25}

\newcommand{\ABadcRange}{0.25--20}

\newcommand{\SlopeLJGMNoPD}{67 of 117 patients positive, sign-flip $p=0.055$}

\newcommand{\QCdeepP}{75\%}
\newcommand{\QCdeepB}{6\%}
\newcommand{\QCBnearCSF}{81\%}
\newcommand{\QCadcP}{831}
\newcommand{\QCadcB}{1148}
\newcommand{\QCBstable}{a median of 39\% (IQR 33--46\%)}
\newcommand{\FLBnear}{$-0.096$ (40/137 positive, Wilcoxon $p=2\times10^{-5}$)}
\newcommand{\FLBfar}{$-0.016$ (66/137, $p=0.11$)}

\newcommand{\FLBcsfadj}{$0.000$ (68/137, $p=0.95$)}
\newcommand{\FLdeepreal}{$+0.017$}
\newcommand{\FLdeepplacebo}{$+0.022$}

\newcommand{\ADCPanat}{$+2.0$ (30/60 positive, $p=0.89$; bootstrap 95\% CI $-69$ to $50$)}
\newcommand{\ADCPanatgeom}{$+14$ ($p=0.85$)}
\newcommand{\ADCPanatcsf}{$+25$ ($p=0.23$)}
\newcommand{\ADCPanatrecov}{0.74}
\newcommand{\ADCPanatinjp}{0.19}

\newcommand{\FLPplacebo}{$-0.012$ ($p=8\times10^{-7}$)}
\newcommand{\FLPplaceboDist}{$-0.014$ ($p=0.002$)}

\newcommand{\FLBcsfinj}{$+0.046$ (88/137 positive, $p=9\times10^{-4}$)}
\newcommand{\ADCPcsfinj}{$+68$ (41/60 positive, $p=0.002$)}
\newcommand{\LJBreal}{$+0.069$ (90/144 positive, Wilcoxon $p=4\times10^{-5}$)}
\newcommand{\LJBnear}{$+0.073$ (93/143, $p=4\times10^{-6}$)}
\newcommand{\LJBfar}{$-0.014$ (65/141, $p=0.59$)}
\newcommand{\LJSreal}{$-0.023$ ($p=0.15$)}
\newcommand{\LJBplacebo}{$-0.012$ (63/138, $p=0.19$)}
\newcommand{\LJBplaceboDist}{$-0.053$ (49/138, $p=7\times10^{-5}$)}
\newcommand{\LJSplacebo}{$-0.028$ ($p=0.005$)}
\newcommand{\LJPreal}{$+0.025$ ($p=0.003$)}
\newcommand{\LJPplacebo}{$+0.005$ ($p=0.26$)}
\newcommand{\LJPplaceboDist}{$-0.021$ ($p=0.045$)}
\newcommand{\LJdeep}{$+0.013$ ($p=0.20$)}
\newcommand{\MirHeadline}{$+78$ (95\% CI 28 to 134; sign-flip $p=0.005$)}
\newcommand{\MirPairs}{$+41$ (95\% CI $-15$ to 99; sign-flip $p=0.17$; 33/60 positive)}
\newcommand{\MirPairsRigid}{$-3$ ($p=0.91$)}
\newcommand{\MirHeadRigid}{$+103$ ($p=0.0013$)}
\newcommand{\MirCSF}{$+55$ (95\% CI 1 to 111; sign-flip $p=0.059$, Wilcoxon $p=0.26$)}
\newcommand{\MirPlacebo}{$+35$ ($p=0.35$)}

\newcommand{\MirPowerFifty}{39\%}
\newcommand{\MirPowerHead}{79\%}
\newcommand{\MirMDE}{81}
\newcommand{\MirPowerWil}{32\% and 75\%}

\newcommand{\MirArmStd}{$+17$}
\newcommand{\MirArmHypo}{$+66$}
\newcommand{\MirDiff}{$37\pm37$ (sign-flip $p=0.32$)}
\newcommand{\MirDiffRigid}{$106\pm39$ ($p=0.007$)}
\newcommand{\MirPairFrac}{44\%}
\newcommand{\VolGlobalTruth}{$+0.089$}
\newcommand{\VolGlobalRec}{$+0.078$}
\newcommand{\VolVentTruth}{$-0.024$}
\newcommand{\VolVentRec}{$+0.030$}

\newcommand{\VolIntensDown}{$+0.01$}
\newcommand{\VolIntensUp}{$+0.10$}
\newcommand{\VolNullBlob}{$-0.03$}
\newcommand{\VolDepthAdj}{61--68 of 144 ($p=0.07$--$0.22$)}
\newcommand{\VolVentRho}{$\rho=0.33$, $p=2\times10^{-4}$}
\newcommand{\VolVentAdjP}{0.20}
\newcommand{\VolDepthADC}{45/60 positive, $p=0.003$}
\newcommand{\ProtDoseLost}{80\%}
\newcommand{\ProtHighDoseFrac}{about 3--4\%}
\newcommand{\ProtLabelAgree}{60\%}
\newcommand{\StSignP}{0.245}
\newcommand{\StMedianCI}{47 (95\% CI $-15$ to 93)}
\newcommand{\StFragile}{2}
\newcommand{\StSpecN}{672}
\newcommand{\StSpecFrac}{95\%}
\newcommand{\StSpecSign}{62\%}
\newcommand{\StSpearman}{40/60 positive, Wilcoxon $p=0.0005$}
\newcommand{\StArmStd}{22/43 positive, Wilcoxon $p=0.32$}
\newcommand{\StArmEqual}{29/43 positive, Wilcoxon $p=0.004$}
\newcommand{\StArmStdRank}{$p\approx0.003$--$0.009$}
\newcommand{\StGammaBoot}{52\%}

\newcommand{\StGammaStd}{1.08~(0.79\text{--}1.54)}
\newcommand{\StGammaHypo}{0.41}

\newcommand{\StCrIwidth}{1.55}
\newcommand{\StBootB}{50}
\newcommand{\StPPCpred}{45}
\newcommand{\StPPCp}{0.02}
\newcommand{\StAddLppd}{+37}
\newcommand{\StAddSE}{19}

\newcommand{\StReliab}{0.73}
\newcommand{\StPowerN}{118}
\newcommand{\StPS}{$\rho=+0.44$, $q=0.01$}
\newcommand{\StPSrobust}{31--51\%}
\newcommand{\StHRmodel}{1.25 (95\% CI 0.85--1.85)}

\newcommand{\StHolmWil}{0.08}
\newcommand{\KinCeilStatic}{7.30\%}
\newcommand{\KinCeilKin}{7.64\%}
\newcommand{\KinFoldSD}{4.1}
\newcommand{\KinKcv}{0.18}
\newcommand{\KinTwoFu}{25}
\newcommand{\KinEarly}{8}
\newcommand{\KinRatioR}{1.00}
\newcommand{\KinRatioP}{0.99}

\newcommand{\KinPair}{16/25 ($p=0.23$)}

\newcommand{\KinNextBackTurn}{10.9\%}

\newcommand{\ABmatched}{4.0 (95\% CI 1.1--22)}
\newcommand{\ABlq}{1.08--1.37}
\newcommand{\ABage}{80 vs 60}
\newcommand{\ABauc}{0.90}
\newcommand{\KinFuRhoPaper}{0.61}
\newcommand{\TxAgeMedian}{70}
\newcommand{\TxArmStdAll}{123}
\newcommand{\TxArmHypoAll}{62}
\newcommand{\TxArmOtherAll}{9}

\newcommand{\TxFuWeeks}{15}
\newcommand{\TxFuWeeksIQR}{6--21}
\newcommand{\TxFlowNoDose}{70}
\newcommand{\TxFlowNoFu}{50}
\newcommand{\TxFlowNoAdc}{84}
\newcommand{\TxRegImproved}{all 241}
\newcommand{\TxNccRigid}{0.74}
\newcommand{\TxNccSyn}{0.88}
\newcommand{\TxTonlyN}{5}
\newcommand{\TxTonlyScans}{8}
\newcommand{\TxTonlyAdcN}{3}
\newcommand{\TxTonlyAdcScans}{4}
\newcommand{\TxQCN}{188}
\newcommand{\TxQCNadc}{93}
\newcommand{\TxSynPos}{35}
\newcommand{\TxSynN}{60}
\newcommand{\TxFlLjP}{p<10^{-4}}
\newcommand{\TxCtlFlConv}{-0.094}
\newcommand{\TxCtlFlConvP}{4\times10^{-6}}
\newcommand{\TxCtlLjConv}{+0.069}
\newcommand{\TxCtlLjConvP}{4\times10^{-5}}
\newcommand{\TxCtlAdcConv}{+48}
\newcommand{\TxCtlAdcConvP}{0.03}
\newcommand{\TxCtlFlPlac}{-0.047}
\newcommand{\TxCtlFlPlacP}{4\times10^{-6}}
\newcommand{\TxCtlFlPlacDist}{-0.034}
\newcommand{\TxCtlFlPlacDistP}{0.11}
\newcommand{\TxCtlLjPlac}{-0.012}
\newcommand{\TxCtlLjPlacP}{0.19}
\newcommand{\TxCtlAdcPlac}{+16}
\newcommand{\TxCtlAdcPlacP}{0.33}
\newcommand{\TxCtlAdcPlacDist}{-23}
\newcommand{\TxCtlAdcPlacDistP}{0.28}
\newcommand{\TxCtlFlFar}{-0.016}
\newcommand{\TxCtlFlFarP}{0.11}
\newcommand{\TxCtlLjFar}{-0.014}
\newcommand{\TxCtlLjFarP}{0.59}
\newcommand{\TxCtlFlCsf}{0.000}
\newcommand{\TxCtlFlCsfP}{0.95}
\newcommand{\TxCtlAdcCsf}{+25}
\newcommand{\TxCtlAdcCsfP}{0.23}
\newcommand{\TxCtlFlCsfInjP}{9\times10^{-4}}
\newcommand{\TxCtlAdcCsfInjP}{0.002}
\newcommand{\TxMirHead}{+78}
\newcommand{\TxMirPairs}{+41}
\newcommand{\TxMirPairsLo}{-15}
\newcommand{\TxMirPairsHi}{99}
\newcommand{\TxMirPairsP}{0.17}
\newcommand{\TxMirCsf}{+55}
\newcommand{\TxMirCsfP}{0.06}
\newcommand{\TxMirParCsfP}{0.04}
\newcommand{\TxMirStrict}{+62}
\newcommand{\TxMirStrictP}{0.049}
\newcommand{\TxMirDist}{+43}
\newcommand{\TxMirDistLo}{-129}
\newcommand{\TxMirDistHi}{234}
\newcommand{\TxMirDiffP}{0.32}
\newcommand{\TxMirSubMinP}{0.09}
\newcommand{\TxArmStdN}{43}
\newcommand{\TxPPCobs}{35}
\newcommand{\TxPowerRhoThree}{51\%}

\newcommand{\TxNextBackStatic}{16.8\%}

\newcommand{\TxCnnObs}{-0.034}
\newcommand{\TxCnnPredAnat}{-0.036}
\newcommand{\TxCnnResid}{+0.001}
\newcommand{\TxCnnResidLo}{-0.008}
\newcommand{\TxCnnResidHi}{0.011}
\newcommand{\TxSaMean}{-0.002}

\newcommand{\TxSaP}{0.88}
\newcommand{\TxSaAfterPDN}{22}

\newcommand{\CnnN}{137}
\newcommand{\CnnScans}{227}
\newcommand{\CnnFracFour}{21\%}
\newcommand{\CnnObs}{$-0.034$ (95\% CI $-0.049$ to $-0.020$, $p<10^{-4}$)}

\newcommand{\CnnPredAnat}{$-0.036$ (95\% CI $-0.047$ to $-0.025$, $p<10^{-4}$)}

\newcommand{\CnnPredDose}{$-0.052$ (95\% CI $-0.063$ to $-0.042$, $p<10^{-4}$)}

\newcommand{\CnnPredBorrow}{$-0.041$ (95\% CI $-0.052$ to $-0.031$, $p<10^{-4}$)}

\newcommand{\CnnResid}{$+0.001$ (95\% CI $-0.008$ to $+0.011$, $p=0.81$)}
\newcommand{\CnnResidInj}{$+0.036$ (95\% CI $+0.027$ to $+0.046$, $p<10^{-4}$)}
\newcommand{\CnnAttrDose}{$-0.0096$ (95\% CI $-0.0112$ to $-0.0080$, $p<10^{-4}$)}
\newcommand{\CnnAttrDoseInj}{$+0.0432$ (95\% CI $+0.0415$ to $+0.0451$, $p<10^{-4}$)}
\newcommand{\CnnAttrBorrow}{$-0.0014$ (95\% CI $-0.0020$ to $-0.0009$, $p<10^{-4}$)}
\newcommand{\CnnAttrBorrowInj}{$-0.0011$ (95\% CI $-0.0015$ to $-0.0007$, $p<10^{-4}$)}
\newcommand{\CnnObsNear}{$-0.055$ (95\% CI $-0.077$ to $-0.035$, $p<10^{-4}$)}
\newcommand{\CnnPredAnatNear}{$-0.057$ (95\% CI $-0.076$ to $-0.040$, $p<10^{-4}$)}
\newcommand{\CnnResidNear}{$+0.002$ (95\% CI $-0.010$ to $+0.013$, $p=0.76$)}
\newcommand{\CnnResidNearInj}{$+0.033$ (95\% CI $+0.021$ to $+0.044$, $p<10^{-4}$)}
\newcommand{\CnnObsPar}{$+0.009$ (95\% CI $-0.004$ to $+0.022$, $p=0.18$)}
\newcommand{\CnnPredAnatPar}{$+0.011$ (95\% CI $+0.005$ to $+0.018$, $p=0.0012$)}
\newcommand{\CnnResidPar}{$-0.003$ (95\% CI $-0.013$ to $+0.009$, $p=0.64$)}
\newcommand{\CnnResidParInj}{$+0.036$ (95\% CI $+0.024$ to $+0.048$, $p<10^{-4}$)}
\newcommand{\CnnObsAll}{$-0.021$ (95\% CI $-0.033$ to $-0.010$, $p=5\times10^{-4}$)}
\newcommand{\CnnPredAnatAll}{$-0.022$ (95\% CI $-0.031$ to $-0.013$, $p<10^{-4}$)}
\newcommand{\CnnResidAll}{$+0.001$ (95\% CI $-0.007$ to $+0.009$, $p=0.83$)}
\newcommand{\CnnResidAllInj}{$+0.036$ (95\% CI $+0.028$ to $+0.045$, $p<10^{-4}$)}
\newcommand{\CnnResidFour}{$+0.025$ (95\% CI $+0.004$ to $+0.049$, $p=0.026$)}

\newcommand{\CnnRecovCI}{69\% (95\% CI 63 to 75\%)}

\newcommand{\CnnAttrShift}{$+0.053$}
\newcommand{\CnnAttrRecov}{106\%}
\newcommand{\CnnBound}{0.015}
\newcommand{\CnnBoundLo}{$-0.011$}
\newcommand{\CnnBoundHi}{0.017}
\newcommand{\CnnRAnat}{0.686}
\newcommand{\CnnRDose}{0.674}
\newcommand{\CnnRBorrow}{0.672}
\newcommand{\CnnRdiff}{$-0.0117$ ($p<10^{-4}$)}
\newcommand{\CnnRdiffInj}{$-0.0152$ ($p<10^{-4}$)}
\newcommand{\CnnRdiffBorrow}{$+0.0025$ ($p=0.013$)}
\newcommand{\SaN}{19}
\newcommand{\SaScans}{78}
\newcommand{\SaPatientsTotal}{27}
\newcommand{\SaTimepoints}{3 to 19}
\newcommand{\SaDtiNoMni}{8}
\newcommand{\SaOddPresc}{57.0}
\newcommand{\SaOddFx}{33}
\newcommand{\SaTRpre}{4.70}
\newcommand{\SaTRpost}{4.37}
\newcommand{\SaCrossUpgrade}{One}
\newcommand{\SaQcReview}{two}
\newcommand{\SaPrimary}{$-0.002$ (95\% CI $-0.026$ to $+0.022$, $p=0.88$; 8 of 19 positive)}
\newcommand{\SaMirror}{$-0.011$ (95\% CI $-0.031$ to $+0.009$, $p=0.28$)}
\newcommand{\SaPlacebo}{$+0.022$ (95\% CI $+0.002$ to $+0.048$, $p=0.084$)}
\newcommand{\SaRealFive}{$+0.022$ (95\% CI $-0.023$ to $+0.076$, $p=0.43$)}
\newcommand{\SaRealMinusPlacebo}{$0.000$ (95\% CI $-0.033$ to $+0.035$, $p>0.99$)}
\newcommand{\SaAccrual}{$+0.048$ (95\% CI $-0.078$ to $+0.161$, $p=0.46$; 12 of 17 positive)}
\newcommand{\SaNawm}{$-0.034$ (95\% CI $-0.058$ to $-0.010$, $p=0.014$)}
\newcommand{\SaUnadj}{$+0.004$ (95\% CI $-0.021$ to $+0.029$, $p=0.77$)}
\newcommand{\SaShiftMinus}{$-0.004$ (95\% CI $-0.028$ to $+0.020$, $p=0.77$)}
\newcommand{\SaShiftPlus}{$-0.001$ (95\% CI $-0.024$ to $+0.023$, $p=0.95$)}
\newcommand{\SaExclReview}{$-0.004$ (95\% CI $-0.027$ to $+0.020$, $p=0.76$)}
\newcommand{\SaExclSubTwentySix}{$-0.002$ (95\% CI $-0.027$ to $+0.024$, $p=0.90$)}
\newcommand{\SaAfterPD}{$-0.004$ (95\% CI $-0.026$ to $+0.017$, $p=0.76$; 22 patients)}
\newcommand{\SaPowThirtySeven}{99\%}
\newcommand{\SaPowThirtySevenMir}{94\%}
\newcommand{\SaPowSeventyEight}{100\%}

\newcommand{\SaPrimWil}{Wilcoxon $p=0.86$, sign test $p=0.65$}
\newcommand{\SaNawmN}{18}
\newcommand{\SaNawmWil}{Wilcoxon $p=0.009$; 4 of 18 positive}
\newcommand{\SaPlaceboLit}{$-0.002$ (95\% CI $-0.018$ to $+0.020$, $p=0.88$)}
\newcommand{\SaRealMinusPlaceboLit}{$+0.024$ (95\% CI $-0.014$ to $+0.064$, $p=0.27$)}
\newcommand{\SaSubFourteen}{$-0.002$ ($p=0.88$)}
\newcommand{\SaPowConstThirtySeven}{>99\%}
\newcommand{\SaPowConstThirtySevenMir}{>99\%}
\newcommand{\SaPowConstSeventyEight}{100\%}
\newcommand{\SaPowConstSeventyEightMir}{100\%}
\newcommand{\SaPowAfterRTThirtySeven}{87\%}
\newcommand{\SaPowAfterRTThirtySevenMir}{52\%}
\newcommand{\SaPowAfterRTSeventyEight}{100\%}
\newcommand{\SaPowAfterRTSeventyEightMir}{100\%}
\newcommand{\SaPowDaySeventyThirtySeven}{18\%}
\newcommand{\SaPowDaySeventyThirtySevenMir}{1\%}
\newcommand{\SaPowDaySeventySeventyEight}{52\%}
\newcommand{\SaPowDaySeventySeventyEightMir}{21\%}
\newcommand{\SaFuMedian}{42}
\newcommand{\SaFuMax}{147}
\newcommand{\SaFuAfterSeventy}{14 of 78 follow-ups, in 12 patients}

\title{Separating Signal from Shortcuts: Negative Controls for Learning Dose--Response from Brain MRI After Glioblastoma Radiotherapy}

\author{
  Arnav Shenoy\\
  \textit{University of Illinois Urbana-Champaign}\\
  \texttt{ashenoy5@illinois.edu}
  \and
  Ricky Savjani\\
  \textit{Department of Radiation Oncology}\\
  \textit{University of California, Los Angeles}
}
\date{December 2026}

\begin{document}
\maketitle

\begin{abstract}
\noindent Follow-up MRI after brain radiotherapy (RT) is hard to read because treatment itself changes the signal. Voxel-wise models that relate these changes to local dose could serve as a normal-tissue reference, but in glioblastoma dose is highest deep in the brain near the ventricles, so a dose association can come from anatomy rather than radiation. We fitted conventional dose--response models to \NfuPatients{} patients from the open CFB-GBM collection (\NadcPatients{} with diffusion imaging) and tested each association with negative controls, including dose maps borrowed from other patients and contralateral mirror-voxel comparisons. Dose associations for FLAIR signal, local volume and the apparent diffusion coefficient (ADC) all survived multiplicity correction. The FLAIR and volume associations, however, were confined to cerebrospinal-fluid boundaries and most likely reflected partial volume and registration. The ADC association passed the borrowed-dose control but was roughly halved by mirror matching. A 3D convolutional network given the dose map learned a dependence on it that added no predictive skill, and a network that never saw dose reproduced the FLAIR dose slope. We then tested the ADC effect under a pre-specified protocol in an independent, densely sampled cohort (SAILOR; \SaN{} patients). It did not replicate ($p=\TxSaP$). The test had \SaPowThirtySeven{} power for an effect of the protocol's size that builds up during RT. It could not rule out an effect that appears only months later. Dose associations learned from routine post-RT brain MRI, by regression or deep learning, need negative controls before they are read as radiation effects.
\end{abstract}


%==============================================================================
\section{Introduction}
%==============================================================================
Standard treatment for newly diagnosed glioblastoma (GBM) is maximal safe resection followed by radiotherapy (RT) with concomitant and adjuvant temozolomide, typically \SI{60}{Gy} in 30 fractions \citep{stupp2005}. Shorter schedules of about \SI{40}{Gy} in 15 fractions are used for older or frailer patients \citep{roa2004,perry2017}; in our cohort this was \SI{40.05}{Gy} in 15 fractions. Follow-up MRI after RT is hard to interpret because treatment itself changes the signal. Early enhancing ``pseudoprogression'' occurs in up to about a fifth of patients \citep{brandsma2008,taal2008}, although some series report a lower incidence \citep{radbruch2015}; it is more frequent in tumors with MGMT promoter methylation \citep{brandes2008}, and response criteria have been revised to account for it \citep{wen2023}. Later, radiation-induced contrast enhancement and necrosis appear months to years after treatment \citep{ruben2006,lawrence2010,eichkorn2022,grey2026}.

The brain outside the tumor also changes, and a growing literature learns these changes from data, relating them to local dose voxel by voxel. A model of the expected radiation effect at any voxel, dose and time would be clinically useful, as a reference against which unexpected change such as tumor growth can be judged. Learning such a model from observational images, however, carries a risk familiar from machine learning in medical imaging: a model can fit a \emph{shortcut}, a feature that is predictive in the training data for reasons unrelated to the target mechanism \citep{geirhos2020,zech2018,degrave2021}. In GBM, the dose distribution itself provides such shortcuts. Dose falls off from a tumor that usually sits deep in one hemisphere, so local dose is correlated with depth, distance from the ventricles and cerebrospinal fluid (CSF), laterality and distance from the resection cavity. Many processes unrelated to radiation vary along exactly these coordinates: ventricular enlargement and partial volume at CSF boundaries, resolving mass effect and edema, residual intensity non-uniformity between sessions, and registration error. Each can yield a dose--response relationship that is statistically strong yet not caused by radiation. Standard safeguards such as patient-level inference and patient-grouped cross-validation protect against pseudo-replication and overfitting, but not against this kind of confounding.

Open data make it possible to study this problem transparently. The CFB-GBM collection \citep{cfbgbm,cfbgbm_paper} provides a baseline and up to two follow-up MRI examinations for 264 GBM patients, with the planned dose for most of them, under an open license. We fitted conventional voxel-wise models to these data, including a population model that borrows the pharmacometric idea that sparse samples from many individuals can identify a shared time course \citep{sheiner1977}. We then asked which learned associations survive negative controls, the epidemiological tool for detecting confounding by checking for associations that cannot be causal \citep{lipsitch2010}. Our contributions are:
\begin{enumerate}
  \item an open, reproducible pipeline that learns voxel-level dose--response relationships for normal-appearing brain from public data, with patient-level inference and a Bayesian population kinetic model;
  \item a set of negative controls for such models (borrowed dose maps, contralateral mirror pairs, anatomy-only models, injected-effect power checks, synthetic registration tests and a tissue-class audit), applied to both regression models and a 3D convolutional network;
  \item a pre-specified test of the one surviving candidate effect in an independent cohort, and an analysis of what sparse follow-up can identify.
\end{enumerate}

%==============================================================================
\section{Related Work}
%==============================================================================
\paragraph{Imaging changes in irradiated normal brain.} Diffusion tensor and diffusion-weighted imaging show dose-dependent changes in white matter that begin during RT and progress over the following year \citep{chapman2012,connor2016,connor2017,zhu2016,karunamuni2017,hope2015}. The direction of change in normal-appearing white matter, however, differs between studies \citep{raschke2019,witzmann2024}. Cortical thinning, hippocampal atrophy and loss of gray- and white-matter volume scale with dose \citep{karunamuni2016,seibert2017,petr2018,nagtegaal2021}. Without masking of abnormal tissue, some segmentation tools overestimate contralateral gray-matter atrophy and lose its dose dependence \citep{gommlich2022}, which shows how sensitive such analyses are to processing choices.

\paragraph{Voxel-level dose--response models.} After proton and photon therapy, voxel-level models of late contrast-enhancing lesions identified dose, linear energy transfer and periventricular location as risk factors \citep{bahn2020,eulitz2023,palkowitsch2026}, and voxel-level mixed-effect models have related dose and linear energy transfer to brain image changes after proton therapy for skull-base tumors \citep{engeseth2021}, and in a pilot study early ADC changes preceded these lesions \citep{sallem2026}. Voxel-based frameworks for associating images with dose are well developed \citep{palma2020,mcwilliam2023}. Time-resolved dose--response models have been fitted to longitudinal imaging in other organs, for example lung density on CT \citep{bernchou2013}. Mathematical models in neuro-oncology have mostly addressed the tumor rather than the normal-tissue response \citep{rockne2010,leder2014}.

\paragraph{Shortcuts, spatial confounding and negative controls.} Deep networks trained on medical images have been shown to exploit hospital-specific signals and other non-causal features that predict the label in the training data \citep{zech2018,degrave2021}, a phenomenon described more generally as shortcut learning \citep{geirhos2020}. In spatial regression, an exposure that varies smoothly in space can be confounded by unmeasured spatially smooth covariates, and adding spatial random effects does not necessarily remove the bias \citep{paciorek2010,hodges2010}. In neuroimaging, inferences that rely on assumptions about spatial structure can inflate false positives severely \citep{eklund2016}. Epidemiology addresses unmeasured confounding with negative controls: exposures that cannot affect the outcome, or outcomes that cannot be affected by the exposure, but that share the confounding structure \citep{lipsitch2010}, and specification-curve analysis shows how much a conclusion depends on analytic choices \citep{simonsohn2020}. Volume-preserving negative-control images have recently been used to expose confounding in radiomic and foundation-model features \citep{readii2026}. To our knowledge, these tools have not been combined systematically for dose--response learning from post-RT brain MRI.

%==============================================================================
\section{Materials and Methods}
%==============================================================================
\subsection{Data}
\begin{figure}[t]
\centering
\begin{tikzpicture}[node distance=7mm, box/.style={draw, rounded corners=2pt, align=center, font=\small, inner sep=4pt, text width=5.2cm}, side/.style={align=left, font=\footnotesize, text width=5.4cm}, >=Stealth]
\node[box] (a) {CFB-GBM v4 (TCIA)\\264 patients};
\node[box, below=of a] (b) {Planned dose map available\\\NdosePatients{} patients};
\node[box, below=of b] (c) {$\geq1$ analysable follow-up MRI\\\NfuPatients{} patients, \NfuScans{} follow-up scans};
\node[box, below=of c] (d) {ADC at baseline and follow-up\\\NadcPatients{} patients, \NadcScans{} follow-up scans};
\draw[->] (a) -- (b); \draw[->] (b) -- (c); \draw[->] (c) -- (d);
\foreach \u/\v/\t in {a/b/{\TxFlowNoDose{} without RTDOSE}, b/c/{\TxFlowNoFu{} without a follow-up passing processing}, c/d/{\TxFlowNoAdc{} without ADC at both times or with too few eligible class-P voxels}}{
  \coordinate (m) at ($(\u.south)!0.5!(\v.north)$);
  \draw[->, gray] (m) -- ++(3.0,0) node[side, anchor=west, text width=4.6cm, text=black] {\t};
}
\node[side, anchor=east, text width=3.0cm, align=right] at ($(c.west)+(-0.3,0)$) {FLAIR and $\log|J|$ analyses};
\node[side, anchor=east, text width=3.0cm, align=right] at ($(d.west)+(-0.3,0)$) {ADC analyses};
\end{tikzpicture}
\caption{Cohort flow (CFB-GBM). PROTEAS (40 patients with brain metastases) was used only for an external audit (Section~\ref{sec:external}), and SAILOR only for the pre-specified confirmatory test (Section~\ref{sec:sailor}).}
\label{fig:flow}
\end{figure}
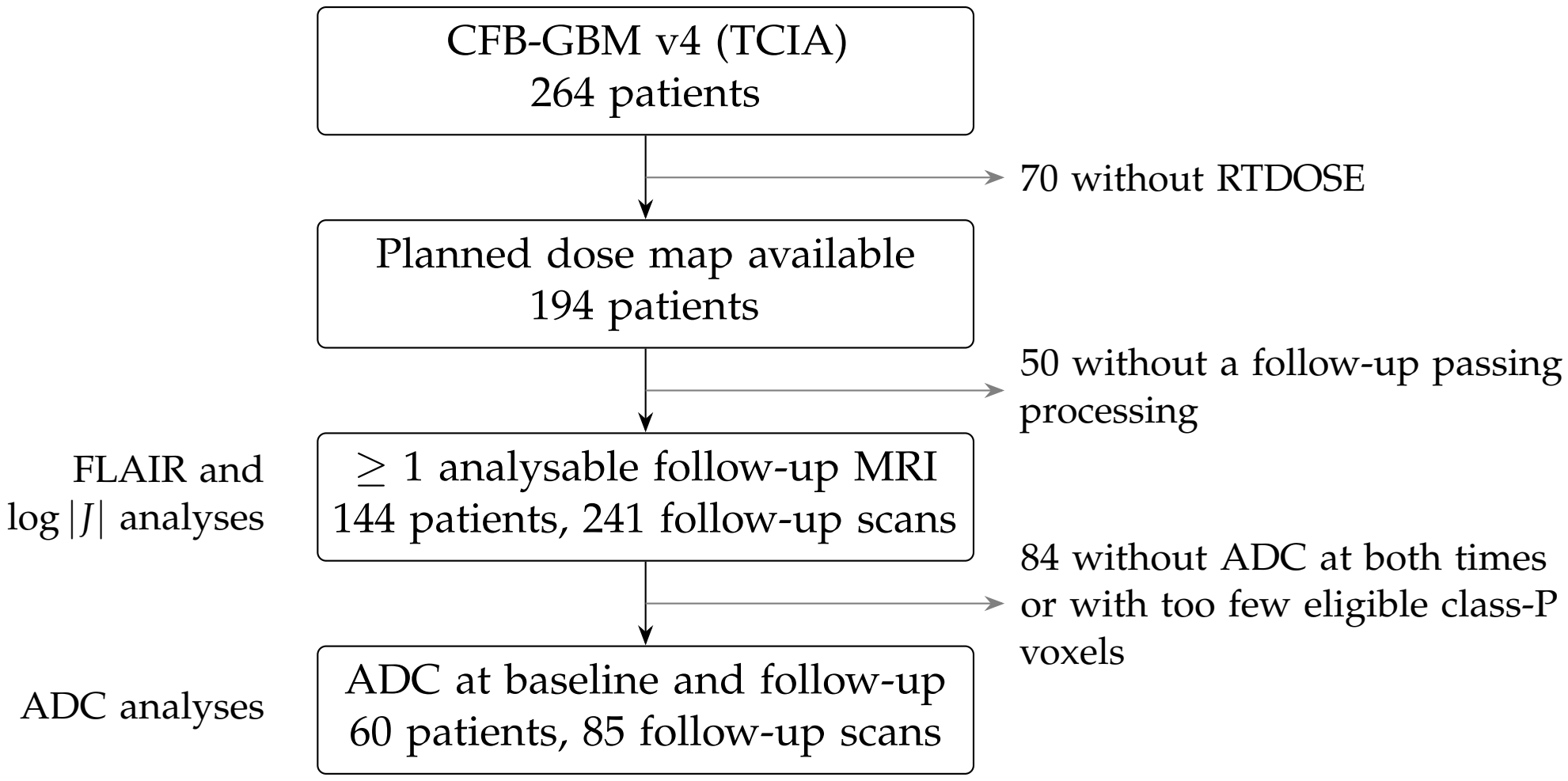

We used version 4 of the CFB-GBM collection on The Cancer Imaging Archive \citep{cfbgbm,clark2013tcia} (CC BY 4.0). It contains newly diagnosed GBM patients treated with radiotherapy and temozolomide. Each patient has MRI at a pre-RT baseline ($t_0$, about one week before RT) and up to two follow-ups ($t_1$, $t_2$). The collection also provides clinical variables (age, sex, WHO performance status, overall survival), prescription and fractionation, and, for a subset, the planned dose distribution (RTDOSE). All images, masks and dose maps are distributed rigidly registered to the baseline post-contrast T1 (T1Gd). Per-time-point brain masks, generated with HD-BET \citep{isensee2019hdbet}, and gross tumor volume (GTV) segmentations are provided with the dataset \citep{cfbgbm_paper}; follow-up GTVs were generated with the released nnU-Net model SegCFB-GBM \citep{isensee2021nnunet,segcfbgbm,cfbgbm_paper}. We included every patient with a dose map (\NdosePatients{} of 264; Figure~\ref{fig:flow}). Apart from the confirmatory cohort (Section~\ref{sec:sailor}), which is distributed under a data-use agreement, no institutional, controlled-access or investigator-held data were used. We downloaded only the files needed (T1Gd, FLAIR and ADC; brain and GTV masks at each time point; dose) and averaged them to \SI{2}{mm} isotropic voxels by block averaging.

\subsection{Image processing and tissue classes}
T1Gd and FLAIR were bias-corrected with N4 \citep{tustison2010}. Each time point was segmented into four classes by $k$-means-initialized Atropos \citep{avants2011atropos} on intensity-standardized FLAIR and T1Gd inside the brain mask, because non-contrast T1-weighted images are not available for most patients. The two middle classes did not correspond to gray and white matter (Section~\ref{sec:res-classes}), so we call them \emph{class P} (parenchymal; mostly deep parenchyma, including white matter) and \emph{class B} (CSF-boundary).

Each follow-up was also deformably registered to baseline with symmetric normalization (SyN) \citep{avants2008} on skull-stripped, bias-corrected T1Gd (mutual information). The warp was applied to all follow-up images and masks, and the log-Jacobian determinant $\log|J|$ was kept as a measure of local volume change. Deformably registered data are primary for the patient-level slopes, the negative controls and the kinetic fits. Figure~\ref{fig:descriptive}, the $\alpha/\beta$ profiles and the two-stage predictor analysis with clinical features use rigidly aligned data. Implementation details are given in Appendix~\ref{app:impl}.

\subsection{Analysis voxels and endpoints}
For each follow-up we analyzed voxels that met all of the following conditions:
\begin{itemize}
  \item inside the brain mask at both times and at least \SI{4}{mm} from its edge;
  \item outside the baseline and follow-up GTVs, and not CSF at baseline;
  \item in class P or B at baseline;
  \item at least \SI{10}{mm} from the baseline GTV;
  \item below \SI{85}{\percent} of the prescribed dose.
\end{itemize}
In the conventional pipeline the last two conditions were applied to the mean of each dose--distance bin; in the control pipelines they were applied to each voxel. FLAIR was normalized per scan by the median of a reference region of analyzed class-P or class-B voxels (at both time points) receiving $<\SI{5}{Gy}$ and lying $\geq\SI{30}{mm}$ from the GTV. The endpoints were the change from baseline in ADC (\adcunit{}) and in normalized FLAIR, and $\log|J|$. Voxels were aggregated into bins by patient, follow-up, \SI{4}{Gy} physical-dose band, distance band and class. Local dose $D$ was converted to the equivalent dose in 2-Gy fractions, $\EQD = D\,(D/n+\alpha/\beta)/(2+\alpha/\beta)$ with $n$ fractions \citep{fowler1989} and $\alpha/\beta=\SI{2}{Gy}$.

\subsection{Conventional models}
\paragraph{Patient-level dose slopes.} For each follow-up scan, bin means were regressed, weighted by voxel count, on $(\EQD/60)^{0.6}$ and $e^{-d/15\,\mathrm{mm}}$, where $d$ is distance to the GTV. The slope is approximately the change at \SI{60}{Gy} $\EQD$. Scan slopes were averaged per patient, weighted by voxel count, and tested across patients, with the patient as the unit of inference. The primary statistic is a two-sided sign-flip permutation test of the mean slope; we also report the number of patients with a positive slope, the sign test and the Wilcoxon signed-rank test. The exponent 0.6 came from an earlier fit to the same data, so we repeated the patient-level test across \StSpecN{} specifications on the deformably registered data in a specification-curve analysis \citep{simonsohn2020}, summarized by the Wilcoxon and sign tests. The specifications varied the exponent (0.3, 0.6, 0.68 or 1.0) or used rank-based per-scan statistics, and varying distance adjustment, bin weighting, patient aggregation, minimum distance from the GTV and progression exclusion. $p$-values for the six deformably registered (SyN) endpoint$\times$class tests were adjusted with Holm's method. These analyses were not pre-registered, so all CFB-GBM results are exploratory.

\paragraph{Population kinetic model.} Let $t$ be the time from the midpoint of RT. The expected change in bin $j$ of scan $k$ of patient $i$ is
\begin{align}
  \mu_{ijk} &= c_{ik} + A_i\, S(\mathrm{EQD2}_j)\, K(t_{ik}) + b_{\text{dist}}\, e^{-d_j/15\,\mathrm{mm}}, \label{eq:mu}\\
  K(t) &= \left(1-e^{-k_{\text{on}} t}\right)\left(P + (1-P)\,e^{-k_{\text{off}} t}\right),\qquad
  S(x) = (x/60\,\mathrm{Gy})^{\gamma}, \qquad A_i = A_{\text{pop}}\, e^{\sigma_A z_i}. \label{eq:K}
\end{align}
$K(t)$ is a phenomenological onset--resolution curve: damage appears at rate $k_{\text{on}}$, and a fraction $1-P$ of it resolves at rate $k_{\text{off}}=r\,k_{\text{on}}$. It is motivated by, but not identical to, the solution of indirect-response (turnover) models \citep{dayneka1993} and two-component dose--response models of longitudinal imaging \citep{bernchou2013}. The term $c_{ik}$ is a free offset for each scan, so the dose effect is identified only from contrasts within a scan. Observations follow a Student-$t$ likelihood with scale $\sqrt{\sigma^2 + s_{ijk}^2/(n_{ijk}/8)}$, where $s_{ijk}$ and $n_{ijk}$ are the within-bin SD and voxel count and 8 voxels count as one effective sample. Each tissue class was fitted separately. Variants had a linear or $E_{\max}$ dose response, or a static response ($K\equiv1$). Models were fitted with NUTS \citep{hoffman2014} in NumPyro \citep{phan2019} and compared by 5-fold cross-validation grouped by patient (Appendix~\ref{app:impl}; priors in Appendix~\ref{app:priors}).

\subsection{Negative controls and geometry-matched comparisons}\label{sec:controls}
\paragraph{Borrowed-dose (cross-patient placebo) control.} Each patient's change was regressed on the dose maps of three other patients, using only voxels whose own $\EQD$ was below \SI{5}{Gy}. A radiation effect cannot produce a slope here, whereas a spatial artifact that shares the stereotyped shape of GBM dose distributions can. We report the fit with the dose term alone and with a distance term added, $e^{-d/15\,\mathrm{mm}}$ with $d$ the distance to the partner's GTV, so that the placebo model has the same form as the real-dose model.

\paragraph{Contralateral homolog (mirror) comparison.} Each baseline image was rigidly registered to its own left--right flipped copy, with the GTV and a \SI{10}{mm} margin masked, to map every voxel $x$ to its homolog $M(x)$ in the other hemisphere. Pairs in which both voxels met the analysis criteria were kept. Per scan, the ADC-change difference between the voxels of a pair was regressed on their difference in $(\EQD/60)^{0.6}$. The two voxels share depth, height and distance from the midline, so dose-independent patterns along these axes cancel. Patient-level inference was as above; we also tested the per-patient difference between the conventional and mirror-pair slopes.

\paragraph{Anatomy-pattern subtraction.} A gradient-boosting model of change was trained on other patients' tissue with $\EQD<\SI{5}{Gy}$, with 5-fold splits by patient. Its features were depth, distance to CSF, distance to the ventricles, distance from the midline, height and class; variants used the CSF-proximity features (distance to CSF, distance to the ventricles, class) or the geometry features (depth, distance from the midline, height) alone. The model's prediction was subtracted from every voxel's scan-centered change before the slope test was re-run.

\paragraph{Power checks.} A control that removes an association is only informative if it would have retained a real effect. For the anatomy-pattern adjustments we added a known effect of $+50\adcunit\times(\EQD/60)^{0.6}$ to ADC (about the median conventional slope) and $+0.05\times(\EQD/60)^{0.6}$ to FLAIR before the adjustment, and measured recovery and detection. For the mirror comparison we estimated power by resampling null-centered patient slopes with each patient's injected increment added.

\paragraph{Registration and tissue-class checks.} The SyN pipeline was applied to synthetic deformations of one real baseline: a global 3\% linear expansion, ventricular enlargement, focal tissue shrinkage, pure intensity changes and a null. We compared the recovered $\log|J|$ with the truth. Tissue classes were characterized by their location (depth below the brain surface, distance from CSF), baseline ADC and stability between sessions.

\subsection{Identifiability of the time course and of \texorpdfstring{$\alpha/\beta$}{alpha/beta}}
To find out whether the design could detect a time course at all, we computed the best cross-validated gain a kinetic model could achieve if its fitted parameters were exactly true, and we simulated data from the fitted model on the real design. We also used a ``predict the next scan'' design, in which one follow-up is used to estimate a patient's sensitivity and the other is predicted. For $\alpha/\beta$ we profiled the likelihood over $\alpha/\beta\in[0.25,20]$\,Gy (rigid data; a shared-amplitude profile on the deformably registered data extended the grid to \SI{1000}{Gy}) and compared the two schedules at matched physical dose (deformably registered data).

\subsection{Between-patient variability}
We related patient sensitivity to baseline features in two ways. The first was two-stage: Spearman correlation with Benjamini--Hochberg correction, and leave-one-out ridge regression (with a permutation test) and random forests. The second placed covariates inside the hierarchical model, with normal or horseshoe priors. The two-stage analysis on rigidly aligned data used clinical features (age, sex, WHO performance status, schedule, body-mass index), GTV volume and baseline ADC; an extended set with image-derived proxies (ventricle size, white-matter-lesion burden, edema volume, tumor location, brain dose and baseline class-P ADC) was evaluated on the deformably registered data. Association with survival was tested with a Cox model landmarked at the last scan.

\subsection{External cohort}\label{sec:external}
PROTEAS \citep{proteas,proteas_paper} contains 40 patients with brain metastases treated with stereotactic radiosurgery or fractionated stereotactic radiotherapy. Each has T1, T1Gd, T2 and FLAIR at baseline and up to five follow-ups, together with the planned dose and lesion segmentations. We processed it with an adapted pipeline (three-class segmentation on non-contrast T1, SyN on T1, reference region below \SI{1}{Gy}; patients with fewer than 1000 reference voxels excluded) and then audited the dose-map alignment, the assignment of treatment courses, the follow-up dates and the tissue labels. After the audit, the dosed tissue was re-analyzed with the affected patients excluded, the dates corrected, the dataset's own tissue labels, lesion masks that included edema with a margin, tissue within \SI{30}{mm} of a lesion, physical dose per \SI{10}{Gy} as the regressor and a distance term $e^{-d/5\,\mathrm{mm}}$.

\subsection{Deep-learning shortcut experiment}\label{sec:cnn}
To test whether a flexible learner learns the same associations, we trained a 3D U-Net \citep{ronneberger2015unet,cicek2016unet3d} to predict voxel-wise FLAIR change from baseline images, using the CFB-GBM FLAIR follow-ups of the control pipeline (\CnnN{} patients, \CnnScans{} follow-ups). The inputs were channels on an $88\times104\times88$ box of \SI{2}{mm} voxels centered on the baseline brain:
\begin{itemize}
  \item baseline FLAIR and T1Gd (N4-corrected, each divided by its reference-region median);
  \item the brain mask;
  \item $e^{-d/15\,\mathrm{mm}}$, where $d$ is the distance to the baseline GTV;
  \item a dose channel, $\EQD/\SI{60}{Gy}$.
\end{itemize}
Three models shared the architecture and training and differed only in the dose channel:
\begin{itemize}
  \item \emph{dose}: the patient's own plan;
  \item \emph{anatomy-only}: no dose channel;
  \item \emph{borrowed}: the plan of the next patient with a voxel table in identifier order (wrapping around at the end), read on the same grid as in the borrowed-dose control.
\end{itemize}
The target was the normalized FLAIR change (follow-up minus baseline, each divided by its reference-region median), centered on its median within each scan. It was defined only at the voxels of the control pipeline's voxel tables: inside both brain masks and $\geq\SI{4}{mm}$ from their edge, outside both GTVs, in class P, B or the FLAIR-hyperintense class at baseline, $\geq\SI{10}{mm}$ from the GTV and $<\SI{85}{\percent}$ of the prescription. Scans needed at least 1000 such voxels. All readouts are reported for classes P and B, the analysis tissue of the rest of the paper, and, as a sensitivity analysis, with the hyperintense class included. Training used:
\begin{itemize}
  \item a Huber loss ($\delta=0.2$) on target voxels;
  \item random $48^3$ patches containing at least 150 target voxels, with left--right flips;
  \item AdamW \citep{loshchilov2019adamw} with a learning rate of $2\times10^{-3}$, weight decay $10^{-4}$ and a one-cycle schedule, for 1500 steps with batch size 6.
\end{itemize}
The network had four resolution levels (three down-sampling steps), base width 12 and instance normalization. Training used 5-fold cross-validation grouped by patient, with the same folds for all models, and every reported prediction is for held-out patients. Each model was trained twice: on the real targets, and on targets with a known effect of $+0.05\times(\EQD/60)^{0.6}$ added (re-centered per scan), the same injected FLAIR effect as in the anatomy-pattern power check.

Three readouts were computed on held-out patients:
\begin{enumerate}
  \item \emph{Skill:} the per-scan Pearson correlation between prediction and observed change, averaged per patient (weighted by voxel count) and then across patients.
  \item \emph{Conventional slope test at the voxel level:} per scan, least squares on $(\EQD/60)^{0.6}$ and $e^{-d/15\,\mathrm{mm}}$, followed by voxel-weighted patient means, a sign-flip test (20{,}000 flips) and a patient bootstrap 95\% CI (5000 resamples); scans needed $\geq300$ voxels and a range of at least 0.2 in $(\EQD/60)^{0.6}$. It was applied to the observed change, to each model's predictions, and to the observed change minus the anatomy-only prediction, a network-based anatomy adjustment.
  \item \emph{Dose-channel effect:} the prediction minus the prediction with the dose channel set to zero, regressed per scan on $(\EQD/60)^{0.6}$ of the plan the model was given (with an intercept and no distance term), and aggregated and tested like the slopes (scans with a dose range of at least 0.1).
\end{enumerate}
Results are reported for all analysis voxels and separately within and beyond \SI{6}{mm} of CSF.

\subsection{Pre-specified confirmatory test}\label{sec:sailor}
SAILOR \citep{sailor} provides \SaPatientsTotal{} patients with high-grade glioma imaged before and after surgery and then at \SaTimepoints{} time points during chemoradiotherapy and adjuvant temozolomide. It includes diffusion tensor imaging (DTI) and planned dose maps in a per-patient MNI space, and is distributed through EBRAINS under a data-use agreement.

\paragraph{Protocol.} Following the logic of preregistration \citep{nosek2018prereg}, we wrote the analysis protocol, validated it on synthetic data with known effects and confounders, and froze it before any SAILOR image was downloaded. The protocol and code were fingerprinted (SHA-256) when frozen and are released with this paper, with the dated amendments; they were not deposited with a third party. Six amendments were made before any dose correlation was computed (Appendix~\ref{app:deviations}). The confirmatory analysis was run once, and all pre-specified SAILOR results are from that run; later checks are labeled post hoc.

\paragraph{Outcome and sessions.} Scanner ADC maps exist mainly before RT, so the outcome was mean diffusivity (MD), the DTI equivalent of ADC. MD was computed per session with a weighted-least-squares tensor fit in DIPY \citep{garyfallidis2014dipy}. Native MD was mapped to the session's MNI T1 at \SI{2}{mm} by composing a rigid b0-to-T1 registration with an affine T1-to-MNI registration.
\begin{itemize}
  \item \emph{Baseline:} the week-0 scan.
  \item \emph{Follow-ups:} every later DTI session up to 26 weeks, excluding scans at or after the first RANO progressive-disease label.
  \item \emph{Tissue:} parenchyma, meaning brain voxels that are not CSF (baseline MD $>1500\adcunit$), lie $\geq\SI{6}{mm}$ from CSF and $\geq\SI{10}{mm}$ from all tumor masks, and receive $<\SI{85}{\percent}$ of the prescription, with pre-specified voxel QC (baseline MD 400--1400 and $|\Delta\mathrm{MD}|<1000\adcunit$) and at least 500 voxels per scan.
\end{itemize}
Scans with low registration mutual information were reviewed visually by A.S. on montages that showed MD and the tumor outline but no dose.

\paragraph{Primary statistic.} For each scan $s$ of patient $i$, an intercept and $e^{-d/15\,\mathrm{mm}}$ were removed from $\Delta$MD by least squares, and $\rho_{is}$ was the Spearman correlation of the residual with planned $\EQD$. Scans were weighted by the delivered fraction of the prescription, $f_s$: $T_i=\sum_s f_s\rho_{is}/\sum_s f_s$. The mean of $T_i$ was tested with a two-sided sign-flip test (200{,}000 flips; the protocol specified stratification by schedule, which does not change the null distribution of independent sign flips). The Wilcoxon and sign tests and a patient-bootstrap 95\% CI (2000 resamples) were also reported.

\paragraph{Controls and power check.} The pre-specified controls were:
\begin{itemize}
  \item \emph{Borrowed dose:} the statistic computed with every other patient's plan and tumor distance, on tissue whose own $\EQD$ is $<\SI{5}{Gy}$. The analysis code also applied the donor restrictions of the CFB-GBM control, which the protocol text does not state, so we report both versions.
  \item \emph{Mirror:} a statistic on left--right voxel pairs of the symmetric template, correlating the $\Delta$MD difference with the $\EQD$ difference.
\end{itemize}
The power check added $k\,f_s(\EQD/60)^{0.6}$ to $\Delta$MD, with $k=37$ and $78\adcunit$ (the CFB-GBM mirror and conventional estimates when the protocol was frozen; with the seeded registration of the final analysis the mirror estimate is $\TxMirPairs$, so $k=37$ is the more demanding test), and estimated power from 1000 patient bootstrap resamples (5000 sign flips each). This assumes that the effect builds up in proportion to the delivered dose.

\paragraph{Decision rule.} The protocol allowed three outcomes:
\begin{itemize}
  \item \emph{confirmed}, if the primary test is positive with $p<0.05$, the borrowed-dose statistic is not significantly positive, and the real statistic on the $<\SI{5}{Gy}$ tissue exceeds the borrowed one;
  \item \emph{not confirmed, with evidence against an effect of the CFB-GBM size}, if $p\geq0.05$ and the power for $k=37$ is at least 80\%;
  \item \emph{inconclusive} otherwise.
\end{itemize}
The mirror test was to count toward confirmation if its power for $k=37$ was at least 80\%.

\paragraph{Secondary and sensitivity analyses.} The secondary analysis was the slope of $\rho_{is}$ on $f_s$ during RT (dose accrual). The sensitivity analyses were:
\begin{itemize}
  \item RT start 7 days earlier or later;
  \item the provided normal-appearing white-matter mask as tissue;
  \item no distance adjustment;
  \item added by amendment: excluding the patient with the rescaled dose map, including post-progression scans, and excluding the two scans flagged for visual review.
\end{itemize}
The protocol also listed a susceptibility-distortion-corrected analysis ``if feasible'' and an exploratory FLAIR analysis; neither was performed.

\paragraph{Post hoc checks.} After the confirmatory run, we compared the code with the protocol and added a small number of checks, all labeled post hoc: the protocol-literal borrowed-dose control, power under other time courses of the effect, and corrections for two deviations (Appendix~\ref{app:deviations}).

\subsection{Software and reproducibility}
All code (Python; ANTsPy, NiBabel, NumPyro/JAX, statsmodels, scikit-learn, SciPy, pandas, lifelines, DIPY, PyTorch \citep{paszke2019pytorch}) is numbered by analysis step and is released at \url{https://github.com/shenoy4365/signal-from-shortcuts}, together with the package versions used (Appendix~\ref{app:impl}). Every CFB-GBM and PROTEAS result, including the deep-learning experiment, can be reproduced from openly downloadable data without access requests. The SAILOR analysis needs the dataset's data-use agreement; its code, protocol and fingerprints are released, but no SAILOR data or patient-level results.

%==============================================================================
\section{Results}
%==============================================================================
% Results section (input from main.tex). Numbers: numbers.tex, numbers_inv.tex and numbers_ext.tex (all generated; see main.tex header).
\subsection{Cohort and registration}
Of 264 patients in CFB-GBM, \NdosePatients{} had a dose map and \NfuPatients{} had at least one follow-up MRI that passed processing (\NfuScans{} follow-up scans; Figure~\ref{fig:flow}, Table~\ref{tab:cohort}). Median age was \TxAgeMedian{} years. Of the \NdosePatients{} patients, \TxArmStdAll{} received \SI{60}{Gy} in 30 fractions, \TxArmHypoAll{} received \SI{40.05}{Gy} in 15 fractions and \TxArmOtherAll{} other schedules (one of them \SI{45}{Gy} in 15 fractions). Follow-ups were acquired a median of \TxFuWeeks{} weeks (IQR \TxFuWeeksIQR) after the end of RT. ADC was available at baseline and follow-up for \NadcPatients{} patients (\NadcScans{} follow-up scans), all on one \SI{1.5}{T} scanner; \KinTwoFu{} of them had two ADC follow-ups. Deformable registration improved the brain-masked normalized cross-correlation between follow-up and baseline T1Gd in \TxRegImproved{} registered pairs (median \TxNccRigid{} rigid, \TxNccSyn{} after SyN).

\begin{table}[htbp]
\centering\small
\begin{adjustbox}{max width=\linewidth}
\begin{tabular}{lrrr}
\toprule
 & All with dose map & ≥1 analysable follow-up & ADC sub-cohort \\
\midrule
patients & 194 & 144 & 60 \\
age, median (IQR) & 70 (60--75) & 70 (60--75) & 65 (60--71) \\
female, n (\%) & 76 (39\%) & 55 (38\%) & 25 (42\%) \\
WHO PS 0–1, n (\%) & 137 (71\%) & 106 (74\%) & 49 (82\%) \\
60 Gy/30 fx & 123 & 101 & 38 \\
40.05 Gy/15 fx & 62 & 36 & 17 \\
other schedule & 9 & 7 & 5 \\
survival, weeks, median (IQR) & 51 (25--73) & 57 (38--78) & 57 (42--76) \\
follow-up scans analyzed & 241 & 241 & 85 \\
weeks from RT end to scan, median (IQR) & 15 (6--21) & 15 (6--21) & 17 (9--23) \\
scanner change at follow-up, n scans & 22 & 22 & 0 \\
\bottomrule
\end{tabular}

\end{adjustbox}
\caption{Cohort characteristics (CFB-GBM, open data). Follow-up scans are counted only when analyzable, so the first two columns share the same scans. Not all patients had a resection; some had a tumor biopsy only. Extent of surgery is not recorded per patient in the collection, so it is not tabulated. IQR: interquartile range; PS: performance status.}
\label{tab:cohort}
\end{table}

\begin{figure}[t]
\centering
\includegraphics[width=\linewidth]{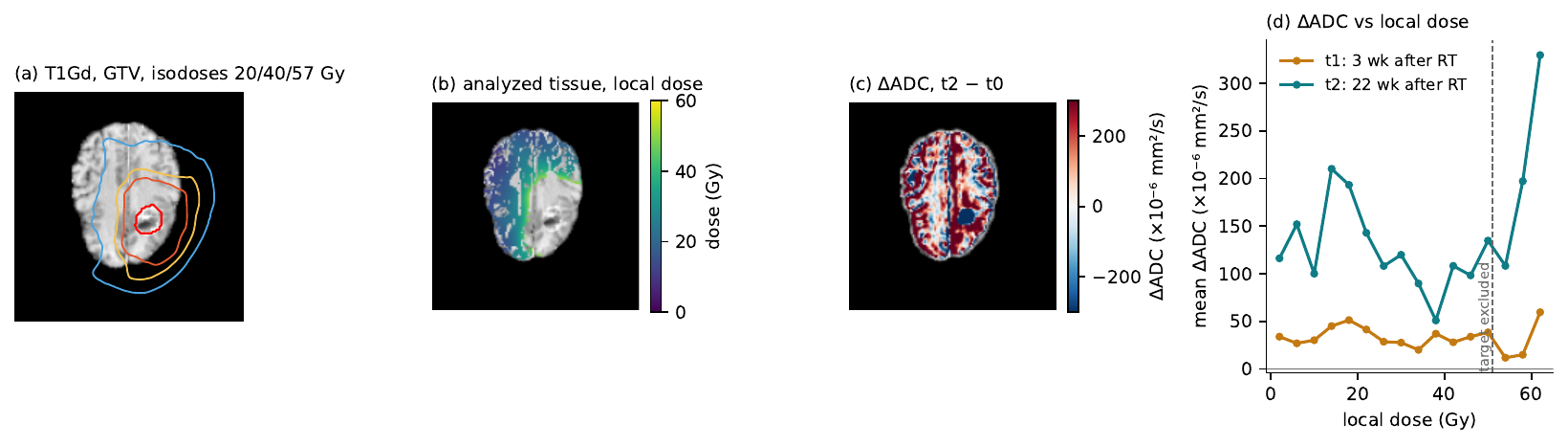}
\caption{Analysis design in one patient. (a) Baseline post-contrast T1 with the GTV (red) and isodose lines. (b) Candidate analysis voxels (class P or B at baseline, $\geq$\SI{10}{mm} from the GTV, $<$\SI{85}{\percent} of the prescription; the follow-up and brain-edge criteria are not applied in this panel), colored by local dose. (c) ADC change at the second follow-up after deformable registration (CSF and brain edge hidden). (d) The patient's mean ADC change per \SI{4}{Gy} dose band at both follow-ups (rigid alignment, classes P and B pooled); the offset between scans is absorbed by a per-scan term, so only the shape across dose within a scan is used. Dashed line: \SI{85}{\percent} of the prescription, above which voxels are excluded.}
\label{fig:example}
\end{figure}

\subsection{Conventional dose--response models}
\begin{figure}[t]
\centering
\includegraphics[width=\linewidth]{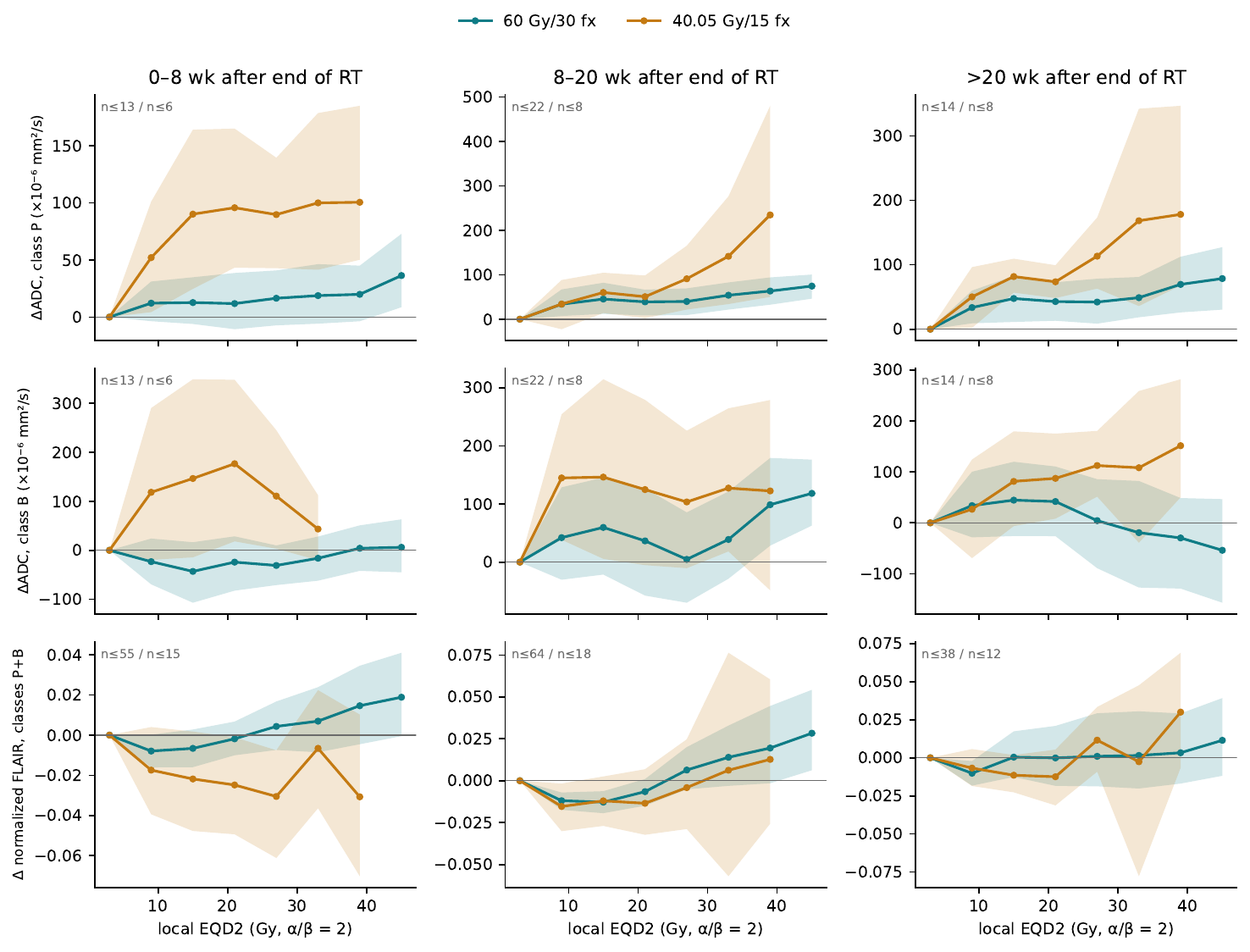}
\caption{Change in analyzed tissue as a function of local $\EQD$ ($\alpha/\beta=\SI{2}{Gy}$), by time after the end of RT and schedule (rigid alignment; FLAIR pooled over classes P and B). Each patient's change is taken relative to the same scan's tissue below \SI{6}{Gy}. Points: means over patients with \SI{95}{\percent} bootstrap intervals; the label in each panel gives the maximum number of patients per point for each schedule. Class P: parenchymal; class B: CSF-boundary (Section~\ref{sec:res-classes}).}
\label{fig:descriptive}
\end{figure}

Figure~\ref{fig:example} illustrates the analysis in one patient. Averaged over patients, change in the analyzed tissue varied with local dose for ADC and FLAIR (Figure~\ref{fig:descriptive}) and for $\log|J|$ (Table~\ref{tab:slopes}). With the patient as the unit of inference (Table~\ref{tab:slopes}), the mean dose slope after deformable registration was positive for ADC in class P, negative for FLAIR in class B and positive for $\log|J|$ in class B. After Holm correction across the six deformably registered endpoint$\times$class tests, all three remained significant, as did a smaller positive $\log|J|$ slope in class P. Taken at face value, these results would imply that radiation raises ADC, lowers FLAIR signal and expands tissue in a dose-dependent way, even far from the tumor.

\begin{table}[htbp]
\centering\small
\begin{adjustbox}{max width=\linewidth}
\IfFileExists{table3_slopes.tex}{\begin{tabular}{lrrrrrr}
\toprule
Endpoint, class, registration & Patients & Positive & Mean slope & Sign-flip $p$ & Holm $p$ & Sign test $p$ \\
\midrule
ADC class P, rigid & 60 & 41 & 100 & 0.0017 & -- & 0.0062 \\
ADC class P, rigid, excl. progression & 48 & 34 & 116 & 0.0019 & -- & 0.0055 \\
ADC class P, SyN & 60 & 35 & 75.6 & 0.0066 & 0.026 & 0.25 \\
ADC class P, SyN, excl. progression & 48 & 31 & 94.8 & 0.0044 & -- & 0.059 \\
ADC class B, rigid & 60 & 32 & 108 & 0.11 & -- & 0.70 \\
ADC class B, rigid, excl. progression & 48 & 24 & 58.6 & 0.40 & -- & 1.00 \\
ADC class B, SyN & 60 & 33 & 42.8 & 0.45 & 0.75 & 0.52 \\
ADC class B, SyN, excl. progression & 48 & 25 & 26.5 & 0.67 & -- & 0.89 \\
FLAIR class P, SyN & 137 & 58 & -0.006 & 0.37 & 0.75 & 0.087 \\
FLAIR class P, SyN, excl. progression & 109 & 43 & -0.011 & 0.16 & -- & 0.035 \\
FLAIR class B, SyN & 137 & 41 & -0.082 & $<10^{-4}$ & $3\times10^{-4}$ & $<10^{-4}$ \\
FLAIR class B, SyN, excl. progression & 109 & 30 & -0.092 & $<10^{-4}$ & -- & $<10^{-4}$ \\
log$|$J$|$ class P, SyN & 144 & 87 & 0.032 & 0.0065 & 0.026 & 0.015 \\
log$|$J$|$ class P, SyN, excl. progression & 117 & 67 & 0.026 & 0.055 & -- & 0.14 \\
log$|$J$|$ class B, SyN & 144 & 90 & 0.066 & $<10^{-4}$ & $3\times10^{-4}$ & 0.0034 \\
log$|$J$|$ class B, SyN, excl. progression & 117 & 74 & 0.061 & $7\times10^{-4}$ & -- & 0.0053 \\
\bottomrule
\end{tabular}
}{\tbd{table pending}}
\end{adjustbox}
\caption{Conventional patient-level dose slopes. For each scan, bin means were regressed, weighted by voxel count, on $(\EQD/60)^{0.6}$ and $e^{-d/15\,\mathrm{mm}}$ ($d$: distance to the GTV); slopes were averaged per patient (units: change at \SI{60}{Gy} $\EQD$; \adcunit{} for ADC, normalized intensity for FLAIR, $\log|J|$ for volume). Positive: patients with slope $>0$. Sign-flip: two-sided permutation test of the mean slope (20{,}000 sign flips; smallest reportable $p$ is $5\times10^{-5}$). Holm: adjusted across the six deformably registered (SyN) tests without exclusions. These are the results \emph{before} negative controls; see Table~\ref{tab:controls}.}
\label{tab:slopes}
\end{table}

\subsection{Tissue-class audit}\label{sec:res-classes}
The $k$-means classes did not correspond to gray and white matter (Appendix Figure~\ref{fig:classes}; \TxQCN{} patients with a four-class baseline segmentation). In deep tissue far from CSF, where white matter dominates, a median of \QCdeepP{} of voxels fell in class P and only \QCdeepB{} in class B. Class B lay within \SI{6}{mm} of CSF for \QCBnearCSF{} of its voxels, its baseline ADC was closer to that of CSF (median \QCadcB{} vs \QCadcP{}\,\adcunit{} for class P), and only \QCBstable{} of its voxels were assigned to class B again at follow-up. Class B is a partial-volume class at CSF boundaries, and class P is mostly deep parenchyma, including white matter.

\subsection{Negative controls for FLAIR and local volume}\label{sec:res-flair}
Table~\ref{tab:controls} summarizes the controls for the three strongest associations; further control results are in Appendix Table~\ref{tab:controls-extra}.

\begin{figure}[t]
\centering
\includegraphics[width=\linewidth]{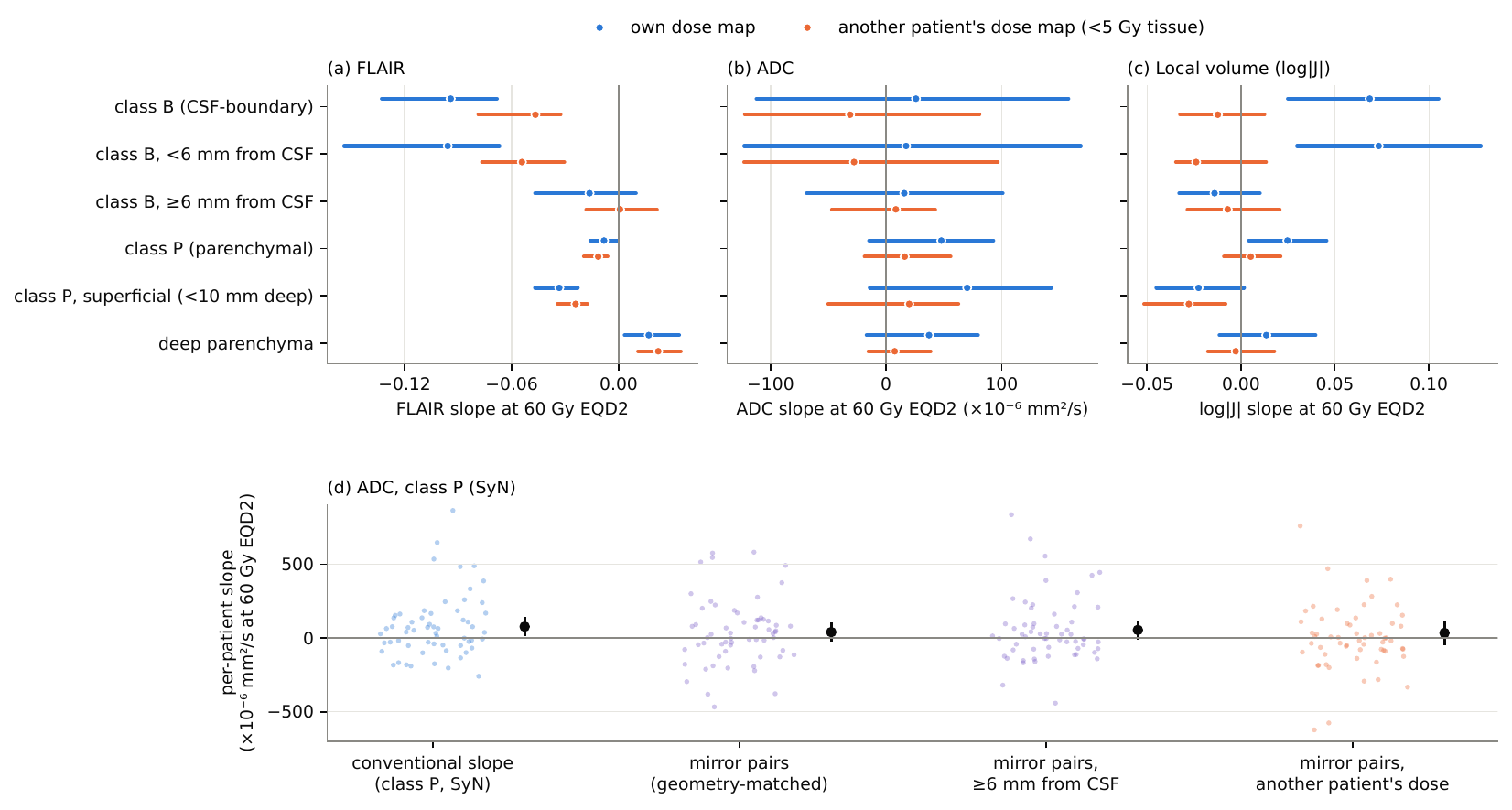}
\caption{Negative controls. (a--c) Median per-patient dose slope (95\% bootstrap CI) against the patient's own dose (blue) and against another patient's dose map in tissue that received $<\SI{5}{Gy}$ (orange, dose term only), which no radiation effect can explain. FLAIR fails this control in parenchyma; ADC passes it; the class-B $\log|J|$ association passes it but is confined to $<\SI{6}{mm}$ from CSF. (d) ADC in class P after deformable registration. From left: the conventional slope on the mirror pipeline's class-P voxels; the geometry-matched mirror-pair slope (each voxel against its contralateral homolog); mirror pairs $\geq\SI{6}{mm}$ from CSF; and mirror pairs with another patient's dose. Dots: patients; black: mean $\pm1.96$ standard errors.}
\label{fig:controls}
\end{figure}

\paragraph{FLAIR.} The class-B FLAIR decrease failed the controls. Another patient's dose map, applied to tissue that received less than \SI{5}{Gy}, reproduced about half of it ($\TxCtlFlPlac$, against $\TxCtlFlConv$ with the patient's own dose; Figure~\ref{fig:controls}a). The decrease was confined to voxels within \SI{6}{mm} of CSF. It was also present contralaterally and $\geq\SI{30}{mm}$ from the tumor, did not depend on scanner change, and was smallest in baseline-hyperintense voxels. Subtracting a CSF-proximity pattern learned from other patients' low-dose tissue removed it entirely, and the same adjustment still detected an injected $+0.05$ effect. In class P the conventional FLAIR slope was not significant, but borrowed dose maps produced a slope there as well, and in deep parenchyma the small increase with the real dose was matched by the placebo.

\paragraph{Local volume.} The class-B $\log|J|$ association passed the borrowed-dose control (Figure~\ref{fig:controls}c), so a dose-shaped pattern shared across patients does not explain it. Three observations point instead to the registration at CSF boundaries. First, like FLAIR, it was confined to voxels within \SI{6}{mm} of CSF. Second, SyN produced a similar signal on synthetic data (Appendix Figure~\ref{fig:jacobian}). It recovered most of a global expansion, but next to enlarging ventricles it reported tissue that truly shrank as expanding, and a pure $+15\%$ intensity change with no motion produced a positive $\log|J|$ of \VolIntensUp{}. Third, adding any single depth or ventricle-proximity covariate to the patient-level test made the association non-significant. Ventricular enlargement correlated with periventricular dose, but not after adjustment for baseline tumor volume and ventricular asymmetry, which points to relief of mass effect. The synthetic test used one patient, so it shows that the registration \emph{can} produce this signal; the CSF confinement and the covariate results indicate that it most likely did.

The smaller class-P $\log|J|$ association passed the borrowed-dose control with the dose term alone. It was not significant in deep parenchyma or after excluding scans with progression, and it rests on the same endpoint that failed the synthetic validation, so we do not count it as a candidate effect.

\subsection{Negative controls for ADC in parenchyma}\label{sec:res-mirror}
ADC in class P passed the borrowed-dose control with and without the distance term (Table~\ref{tab:controls}; Figure~\ref{fig:controls}b). Across \StSpecN{} analysis specifications, \StSpecFrac{} gave Wilcoxon $p<0.05$, but only \StSpecSign{} did so by the sign test. Further ADC results are in Appendix Table~\ref{tab:adc-extra}.

The geometry-matched comparison was inconclusive (Figure~\ref{fig:controls}d). A homolog that also met the analysis criteria existed for a median of \MirPairFrac{} of class-P voxels per scan. Comparing each such voxel with its homolog, which shares depth, height and distance from the midline, roughly halved the slope ($\TxMirPairs$ against $\TxMirHead\adcunit$ for the conventional slope on the same voxels), but the per-patient difference between the two estimates was not significant ($p=\TxMirDiffP$). The data cannot distinguish a halved effect from an unchanged one. With rigid alignment the mirror-pair slope was close to zero and significantly below the conventional slope. Within the deformably registered data, no subgroup was significant on its own (smallest $p=\TxMirSubMinP$), and only one of 15 pair variants reached nominal significance. The mirror-pair borrowed-dose control was null. The mirror test had \MirPowerHead{} power for an effect of the conventional size, and the smallest effect it could detect with 80\% power was about \MirMDE\adcunit.

The anatomical adjustments did not agree. Adding ventricle- and sulcal-CSF-proximity terms as covariates within each scan \emph{strengthened} the class-P association. Subtracting a non-linear anatomy pattern learned by gradient boosting from other patients' low-dose tissue reduced the median slope from $\TxCtlAdcConv$ to $\TxCtlAdcCsf$ with CSF-proximity features, and further with geometry or all six features. Only the CSF-proximity adjustment kept its power: it detected an injected $+50$ effect ($p=\TxCtlAdcCsfInjP$), whereas the six-feature adjustment recovered most of that effect but did not detect it.

\begin{table}[htbp]
\centering\small
\begin{adjustbox}{max width=\linewidth}
\begin{tabular}{p{0.30\linewidth}p{0.22\linewidth}p{0.22\linewidth}p{0.22\linewidth}}
\toprule
Test & FLAIR, class B & $\log|J|$, class B & ADC, class P \\
\midrule
Conventional patient-level slope & $\TxCtlFlConv$; $p=\TxCtlFlConvP$ & $\TxCtlLjConv$; $p=\TxCtlLjConvP$ & $\TxCtlAdcConv$; $p=\TxCtlAdcConvP$ \\
Borrowed dose, tissue $<\SI{5}{Gy}$ (should be null) & $\TxCtlFlPlac$, $p=\TxCtlFlPlacP$ (dose only); $\TxCtlFlPlacDist$, $p=\TxCtlFlPlacDistP$ (with distance) & $\TxCtlLjPlac$, $p=\TxCtlLjPlacP$ & $\TxCtlAdcPlac$, $p=\TxCtlAdcPlacP$; $\TxCtlAdcPlacDist$, $p=\TxCtlAdcPlacDistP$ \\
Restricted to $\geq\SI{6}{mm}$ from CSF & $\TxCtlFlFar$, $p=\TxCtlFlFarP$ & $\TxCtlLjFar$, $p=\TxCtlLjFarP$ & mirror pairs: mean $\TxMirCsf$, sign-flip $p=\TxMirCsfP$ \\
CSF-proximity pattern removed & $\TxCtlFlCsf$, $p=\TxCtlFlCsfP$ & -- & $\TxCtlAdcCsf$, $p=\TxCtlAdcCsfP$ \\
\quad same, with injected effect & detected, $p=\TxCtlFlCsfInjP$ & -- & detected, $p=\TxCtlAdcCsfInjP$ \\
Contralateral homolog (mirror pairs) & -- & -- & mean $\TxMirPairs$ ($\TxMirPairsLo$ to \TxMirPairsHi), $p=\TxMirPairsP$; conventional on the same pipeline $\TxMirHead$ \\
\midrule
Interpretation & Artifact: CSF partial volume. & Artifact: registration at CSF boundaries. & Candidate; not replicated in SAILOR. \\
\bottomrule
\end{tabular}
\end{adjustbox}
\caption{The three strongest conventional associations under negative controls (deformably registered data). Slopes are in units of the change at \SI{60}{Gy} $\EQD$ (FLAIR: normalized intensity; $\log|J|$; ADC: \adcunit{}). Values are per-patient medians with Wilcoxon $p$ from the control pipeline (per-voxel inclusion criteria), except the mirror rows, which give the patient mean with 95\% CI and sign-flip $p$. They differ from Table~\ref{tab:slopes} mainly because that table reports patient means with sign-flip $p$; the pipeline difference itself is small.}
\label{tab:controls}
\end{table}

\subsection{Robustness of the conventional ADC result}\label{sec:res-fragile}
The conventional ADC result rested on a few patients. Only \TxSynPos{} of \TxSynN{} patients had a positive slope (sign test $p=\StSignP$), the median slope was \StMedianCI{}, and removing the \StFragile{} most positive patients made the Wilcoxon test non-significant. With Wilcoxon instead of sign-flip $p$-values, the Holm-adjusted $p$ for ADC was \StHolmWil{}. In the \TxArmStdN{} patients not on \SI{40.05}{Gy}/15, the voxel-weighted slope was not significant, whereas equal-weight and rank-based slopes were. The population model understated this uncertainty: in a refit, the posterior standard deviation of the effect at \SI{60}{Gy} was about \StCrIwidth{} times smaller than that of a patient bootstrap (\StBootB{} resamples). Its apparent concavity ($\gamma=\GMSyngamma$, 90\% CrI) came from the hypofractionated arm ($\gamma=\StGammaHypo$), where it is confounded with age. The other patients gave $\gamma=\StGammaStd$, and a patient bootstrap gave $\gamma>1$ in \StGammaBoot{} of resamples. Fitted parameters are listed in Appendix Table~\ref{tab:params} for completeness.

\subsection{Identifiability of the time course}
\begin{figure}[t]
\centering
\IfFileExists{figures/fig4_cv.pdf}{\includegraphics[width=0.75\linewidth]{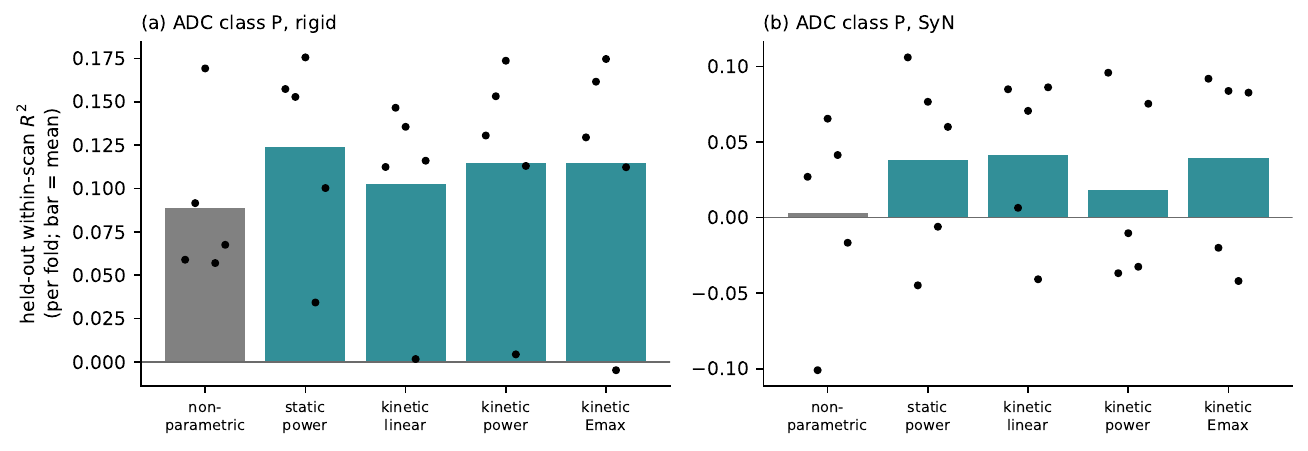}}{\tbd{figure pending}}
\caption{Patient-grouped 5-fold cross-validation for ADC in class P: within-scan variance of ADC change explained in held-out patients, relative to a model without dose. Dots: folds; bars: mean. SyN: deformably registered follow-ups.}
\label{fig:cv}
\end{figure}

On held-out patients a static dose response predicted ADC change as well as every kinetic model (Figure~\ref{fig:cv}). After registration, within-scan $R^2$ was \GMSyncvStatic{} for the static model and 1.8--4.1\% for the kinetic variants, and the static model had the highest log predictive density. The design explains this. If the fitted kinetic model were exactly true with known parameters, patient-grouped cross-validation could gain at most \KinCeilStatic{} to \KinCeilKin{} of within-scan variance, against a fold-to-fold standard deviation of \KinFoldSD{} points, because the fitted $K(t)$ varies little across the actual scan times (coefficient of variation \KinKcv{}; Appendix Figure~\ref{fig:design}). Only \KinTwoFu{} of \NadcPatients{} patients had two ADC follow-ups, and only \KinEarly{} of these had their first follow-up within 10 weeks of the RT midpoint. The posterior standard deviations of the recovery and persistence parameters were \KinRatioR{} and \KinRatioP{} times their prior standard deviations. Within patients, the dose slope was reproducible between follow-ups (Spearman \KinFuRhoPaper{}) and increased from the first to the second follow-up in \KinPair{} patients. In a ``predict the next scan'' design, which gives kinetics more leverage, kinetic models still did not help (backward prediction: \TxNextBackStatic{} for the static model, \KinNextBackTurn{} for the turnover model), and no patient-specific model beat population-only prediction.

\subsection{Identifiability of \texorpdfstring{$\alpha/\beta$}{alpha/beta}}
The profiles used rigidly aligned data (Appendix Figure~\ref{fig:ab} shows the FLAIR profiles); the matched-dose comparison used deformably registered data. Within one schedule, $\alpha/\beta$ changes only the curvature of the dose response, which trades off against $\gamma$, and the profile likelihood was flat (\ABadcRange{}\,Gy for ADC outside the target). A very low $\alpha/\beta$ (\ABallBest{}\,Gy) was favored only when the target was included, or when all patients shared one amplitude. Between schedules, at matched physical dose ($\leq\SI{34}{Gy}$), slopes in the hypofractionated arm were \ABmatched{} times those in the standard arm. The linear--quadratic model allows only \ABlq{}-fold (for $\alpha/\beta$ of 1--10 Gy and $\gamma=0.68$), although the interval reaches that range, and the arms differed in age (median \ABage{} years; AUC \ABauc{}).

\subsection{Between-patient variability}\label{sec:res-var}
No baseline feature robustly predicted patient sensitivity. With rigidly aligned data, the best two-stage association was \PredBest{}; leave-one-out ridge gave $R^2=\PredRidge$ (permutation $p=\PredPerm$). The per-patient estimates had reliability \StReliab{}, so attenuation does not explain this. With \NadcPatients{} patients, power for a true correlation of 0.3 is about \TxPowerRhoThree{}, and about \StPowerN{} patients would be needed for 80\%. The log-normal patient amplitude, which forces every patient's effect to have the sign of the population effect, failed a posterior-predictive check: it predicted \StPPCpred{} patients with a positive slope against \TxPPCobs{} observed ($p=\StPPCp$). An additive (sign-free) patient effect predicted held-out patients better ($\Delta$lppd \StAddLppd{}, SE \StAddSE{}). Covariates inside the hierarchical model did not reduce $\sigma_A$. Baseline-adjusted slopes were larger in frailer, older patients on the short schedule (WHO PS: \StPS{}), but this was significant for only \StPSrobust{} of slope definitions and overlaps with the schedule effect. Sensitivity was not robustly associated with survival (hazard ratio \StHRmodel{} for the model-based estimate).

\subsection{External cohort audit}
PROTEAS has no diffusion imaging, so it could not test the ADC endpoint. An audit of the other endpoints found problems that rule them out as processed: dose maps that missed the lesion in three patients (offset from it, largely outside the brain, or mirrored left to right); treatment courses mixed or summed, or the fractionation misrecorded, in three to four patients; day/month swaps in some follow-up dates; agreement of only \ProtLabelAgree{} between our tissue classes and the dataset's own gray-matter labels; and loss of about \ProtDoseLost{} of the tissue receiving $\geq\SI{5}{Gy}$ to the \SI{10}{mm} exclusion margin, which left only \ProtHighDoseFrac{} of analyzed voxels at $\geq\SI{5}{Gy}$. After the affected patients were excluded and the dates and labels corrected, FLAIR, T1 and $\log|J|$ in the dosed tissue within \SI{30}{mm} of lesions were null or borderline. Volume change in the high-dose shell tracked lesion and edema shrinkage, that is, tumor response.

\subsection{Deep-learning shortcut experiment}\label{sec:res-cnn}
Table~\ref{tab:cnn} lists all readouts of the experiment.

\begin{figure}[t]
\centering
\includegraphics[width=\linewidth]{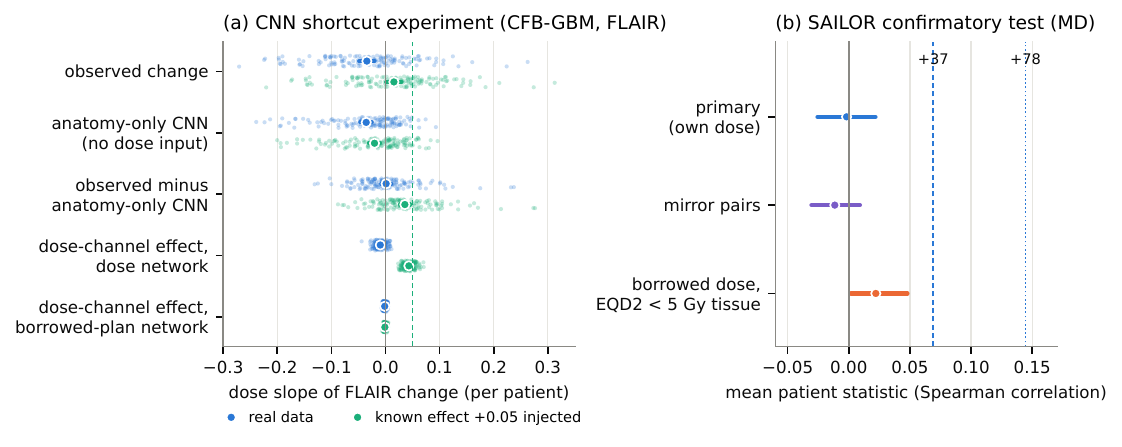}
\caption{(a) Deep-learning shortcut experiment (CFB-GBM, FLAIR, classes P and B, \CnnN{} patients, held-out predictions). Per-patient dose slopes (dots) with mean and patient-bootstrap 95\% CI, on real data (blue) and with a known effect of $+0.05\times(\EQD/60)^{0.6}$ injected (green; dashed line: injected size). The top three rows show the per-scan slope on $(\EQD/60)^{0.6}$, adjusted for distance to the GTV, of the observed change, of the predictions of the anatomy-only network (which never sees dose), and of the observed change minus those predictions. The bottom two rows show the dose-channel effect (prediction minus prediction with the dose channel zeroed) of the dose network and of the network trained with a borrowed plan, regressed on the plan each was given. (b) SAILOR confirmatory test (\SaN{} patients). Mean and patient-bootstrap 95\% CI of the per-patient statistic: for the primary test, $T_i$, the distance-adjusted Spearman correlation of MD change with planned $\EQD$; for mirror pairs, the correlation of the within-pair MD-change difference with the $\EQD$ difference; and for borrowed dose (version with donor restrictions), $T_i$ computed with other patients' plans in tissue with own $\EQD<\SI{5}{Gy}$. Per-patient values are not shown (data-use agreement). Dashed and dotted lines: mean primary statistic after injecting effects of $+37$ and $+78\adcunit$ at \SI{60}{Gy} into the same data (the CFB-GBM mirror and conventional estimates fixed in the protocol).}
\label{fig:cnnsailor}
\end{figure}

\paragraph{Anatomy explains the learned slope.} In the \CnnN{} patients of this experiment, observed FLAIR change in classes P and B had a negative dose slope that, as in Section~\ref{sec:res-flair}, was concentrated within \SI{6}{mm} of CSF (Figure~\ref{fig:cnnsailor}a). The anatomy-only network never saw a dose map, yet its held-out predictions reproduced the slope ($\TxCnnPredAnat$, against $\TxCnnObs$ observed). After its prediction was subtracted, no dose association was left ($\TxCnnResid$, 95\% CI $\TxCnnResidLo$ to \TxCnnResidHi), near CSF or beyond it. The same held when the baseline FLAIR-hyperintense class, \CnnFracFour{} of the training voxels, was included. Within that class alone a small positive residual remained (exploratory, not corrected for multiplicity).

\paragraph{Power of the adjustment.} With the known $+0.05$ effect injected, the anatomy-only adjustment kept \CnnRecovCI{} of it; the network absorbed the rest through its anatomical inputs. Scaled by this recovery, the real-data residual is compatible with FLAIR effects between about \CnnBoundLo{} and $+$\CnnBound{} at \SI{60}{Gy} $\EQD$. A positive effect larger than about a third of the injected one is unlikely. This bound comes from one network trained with one random seed.

\paragraph{Dose network.} The network trained with each patient's own plan learned to use it: zeroing the dose channel changed its predictions in proportion to the planned dose. The network trained with a borrowed plan showed almost no such dependence. The dose input did not make the predictions more accurate. The mean per-scan correlation with the observed change was \CnnRDose{} for the dose network and \CnnRAnat{} for the anatomy-only network, and the borrowed-plan network fell in between. Both networks that received a plan predicted steeper slopes than the data, so part of the excess was not specific to the patient's own dose.

\paragraph{Skill and attribution with an injected effect.} With the injected effect, the dose network's dose-channel effect shifted by \CnnAttrShift{} (about \CnnAttrRecov{} of the injected effect), yet its skill stayed below that of the anatomy-only network. Attribution to the dose input thus responded to a shortcut and to a real effect alike, and the skill comparison missed a real effect of this size.

\begin{table}[htbp]
\centering\footnotesize
\begin{adjustbox}{max width=\linewidth}
\begin{tabular}{L{0.20\linewidth}L{0.18\linewidth}L{0.18\linewidth}L{0.18\linewidth}L{0.18\linewidth}}
\toprule
Readout & Classes P and B & $<\SI{6}{mm}$ from CSF & $\geq\SI{6}{mm}$ from CSF & With hyperintense class \\
\midrule
\multicolumn{5}{l}{\emph{Per-scan dose slope (distance-adjusted)}}\\
Observed change & \CnnObs & \CnnObsNear & \CnnObsPar & \CnnObsAll \\
Anatomy-only prediction & \CnnPredAnat & \CnnPredAnatNear & \CnnPredAnatPar & \CnnPredAnatAll \\
Observed minus anatomy-only & \CnnResid & \CnnResidNear & \CnnResidPar & \CnnResidAll \\
\quad same, injected $+0.05$ & \CnnResidInj & \CnnResidNearInj & \CnnResidParInj & \CnnResidAllInj \\
Dose-network prediction & \CnnPredDose & & & \\
Borrowed-plan prediction & \CnnPredBorrow & & & \\
\midrule
\multicolumn{5}{l}{\emph{Dose-channel effect}}\\
Dose network & \CnnAttrDose & \multicolumn{3}{l}{injected $+0.05$: \CnnAttrDoseInj} \\
Borrowed-plan network & \CnnAttrBorrow & \multicolumn{3}{l}{injected $+0.05$: \CnnAttrBorrowInj} \\
\midrule
\multicolumn{5}{l}{\emph{Skill (mean per-scan Pearson $r$)}}\\
Anatomy-only / dose / borrowed & \CnnRAnat{} / \CnnRDose{} / \CnnRBorrow & \multicolumn{3}{L{0.56\linewidth}}{dose minus anatomy-only \CnnRdiff{} (injected: \CnnRdiffInj); dose minus borrowed \CnnRdiffBorrow} \\
\bottomrule
\end{tabular}
\end{adjustbox}
\caption{Deep-learning shortcut experiment (CFB-GBM, FLAIR, \CnnN{} patients, held-out predictions). Slopes are patient means of the per-scan slope on $(\EQD/60)^{0.6}$, with patient-bootstrap 95\% CI and sign-flip $p$. Scaled by the lower limit of the recovery, the upper bound on a real FLAIR effect is \CnnBoundHi{}. The last column also includes the baseline FLAIR-hyperintense class; within that class alone the residual was \CnnResidFour{} (exploratory).}
\label{tab:cnn}
\end{table}

\subsection{Pre-specified confirmatory test}\label{sec:res-sailor}
\paragraph{Cohort and QC.} Of the \SaPatientsTotal{} SAILOR patients, \SaN{} had a dose map, a baseline and at least one follow-up before progression, giving \SaScans{} follow-up scans. All analyzed diffusion scans were acquired on one \SI{3}{T} scanner with the same DTI protocol. \SaCrossUpgrade{} patient's follow-up was acquired after a software upgrade that shortened the repetition time from \SaTRpre{} to \SI{\SaTRpost}{s}, while that patient's baseline was acquired before it. Follow-ups were a median of \SaFuMedian{} days after baseline (maximum \SaFuMax{}), and only \SaFuAfterSeventy{}, were acquired from day 70 onward. The \SaQcReview{} scans flagged by low registration mutual information were judged aligned on the dose-free montages (one as borderline), so no scan was excluded.

\paragraph{Primary result and decision.} The protocol decision was \emph{not confirmed, with evidence against an effect of the CFB-GBM size}. The mean primary statistic was $\TxSaMean$ ($p=\TxSaP$; Figure~\ref{fig:cnnsailor}b, Table~\ref{tab:sailor-sens}). Under the pre-specified assumption that an effect builds up with the delivered dose, the test had \SaPowThirtySeven{} power for the CFB-GBM mirror estimate fixed in the protocol ($+37\adcunit$ at \SI{60}{Gy}) and \SaPowSeventyEight{} for the conventional estimate ($+78$; Table~\ref{tab:sailor-power}). The upper confidence limit of the observed statistic is about a third of the value expected under the smaller of the two effects.

\paragraph{Controls.} The mirror test was also null. The borrowed-dose statistic, computed with the donor restrictions of the analysis code, was not significant by the pre-specified sign-flip test; its bootstrap interval just excluded zero. It was the same size as the real statistic on the same patients' $<\SI{5}{Gy}$ tissue. In the protocol-literal version (post hoc), which removes the donor restrictions so that the real and borrowed statistics use the same voxels, the borrowed-dose statistic was close to zero. Neither version affects the decision, which rests on the null primary test.

\paragraph{Sensitivity analyses.} Every pre-specified sensitivity analysis on the primary tissue agreed with the primary result (Table~\ref{tab:sailor-sens}). The post-progression analysis is reported for all \TxSaAfterPDN{} patients, as the protocol specifies (Appendix~\ref{app:deviations}); the post-progression scans did not go through scan QC. With the correct 30 fractions for the one misassigned patient, the primary result was unchanged, and the dose-accrual slope during RT was not significant.

\begin{table}[htbp]
\centering\small
\begin{adjustbox}{max width=\linewidth}
\begin{tabular}{ll}
\toprule
Analysis & Mean statistic \\
\midrule
Primary & \SaPrimary{}; \SaPrimWil{} \\
Mirror pairs & \SaMirror{} \\
Borrowed dose, donor restrictions & \SaPlacebo{} \\
\quad real dose, same $<\SI{5}{Gy}$ tissue & \SaRealFive{} \\
\quad real minus borrowed & \SaRealMinusPlacebo{} \\
Borrowed dose, protocol-literal$^{d}$ & \SaPlaceboLit{} \\
\quad real minus borrowed & \SaRealMinusPlaceboLit{} \\
\midrule
RT start 7 days later & \SaShiftMinus{} \\
RT start 7 days earlier & \SaShiftPlus{} \\
No distance adjustment & \SaUnadj{} \\
Without the patient with the rescaled dose map$^{a}$ & \SaExclSubTwentySix{} \\
Without the two reviewed scans$^{a}$ & \SaExclReview{} \\
Including post-progression scans$^{a,b}$ & \SaAfterPD{} \\
Misassigned patient with 30 fractions$^{d}$ & \SaSubFourteen{} \\
Provided white-matter mask (different tissue)$^{c}$ & \SaNawm{}; \SaNawmWil{} \\
\midrule
Dose-accrual slope during RT (secondary) & \SaAccrual{} \\
\bottomrule
\end{tabular}
\end{adjustbox}
\caption{SAILOR results: mean per-patient statistic $T_i$ (or its mirror or borrowed-dose analog) with patient-bootstrap 95\% CI and sign-flip $p$. $^{a}$Added by amendment before any dose correlation was computed. $^{b}$Corrected post hoc to include all \TxSaAfterPDN{} patients (Appendix~\ref{app:deviations}). $^{c}$\SaNawmN{} patients; not interpreted as a decrease (see text). $^{d}$Post hoc.}
\label{tab:sailor-sens}
\end{table}

\paragraph{White-matter subset.} In the provided normal-appearing white-matter mask (\SaNawmN{} patients; one had an empty mask) the statistic was negative. The protocol noted in advance (Amendment~3) that the primary statistic leaned negative on synthetic null data, in one simulation of 10 patients, and stated that a significantly negative primary statistic is evidence of an MD decrease only if the mirror test is also significantly negative. No mirror test was specified for this subset, and the mirror test on the primary tissue was null. We do not interpret the white-matter result as a decrease.

\paragraph{Power under other time courses (post hoc).} The pre-specified power check assumes that the effect grows with the delivered dose, which places much of it in the scans acquired during RT, whereas the CFB-GBM follow-ups were taken months after RT. We repeated the check with other time courses (Table~\ref{tab:sailor-power}). Power for $+37$ stayed high for an effect constant from baseline or present only after the end of RT, although the mirror test had only moderate power for the latter. For an effect present only from day 70 it fell to \SaPowDaySeventyThirtySeven{}.

\begin{table}[htbp]
\centering\small
\begin{tabular}{lcccc}
\toprule
 & \multicolumn{2}{c}{$+37\adcunit$} & \multicolumn{2}{c}{$+78\adcunit$} \\
\cmidrule(lr){2-3}\cmidrule(lr){4-5}
Time course of the injected effect & Primary & Mirror & Primary & Mirror \\
\midrule
Builds up with delivered dose (pre-specified) & \SaPowThirtySeven & \SaPowThirtySevenMir & \SaPowSeventyEight & -- \\
Constant from baseline & \SaPowConstThirtySeven & \SaPowConstThirtySevenMir & \SaPowConstSeventyEight & \SaPowConstSeventyEightMir \\
Present only after the end of RT & \SaPowAfterRTThirtySeven & \SaPowAfterRTThirtySevenMir & \SaPowAfterRTSeventyEight & \SaPowAfterRTSeventyEightMir \\
Present only from day 70 & \SaPowDaySeventyThirtySeven & \SaPowDaySeventyThirtySevenMir & \SaPowDaySeventySeventyEight & \SaPowDaySeventySeventyEightMir \\
\bottomrule
\end{tabular}
\caption{SAILOR power for effects of the CFB-GBM mirror ($+37$) and conventional ($+78$) size at \SI{60}{Gy} $\EQD$. Only the first row was pre-specified; the others are post hoc.}
\label{tab:sailor-power}
\end{table}

%==============================================================================
\section{Discussion}
%==============================================================================
% Discussion (input from main.tex)
A dose association in post-RT brain MRI can pass conventional tests and still come from anatomy. Of the three strongest associations here, two were traced to artifacts at CSF boundaries and the third did not replicate in an independent cohort.

\paragraph{Dose geometry as a confounder.} In GBM, dose is high deep in the brain, near the ventricles and on one side, so any change that varies along those axes for other reasons correlates with dose. Examples are partial volume at enlarging CSF spaces, registration behavior near the ventricles and cavity, residual intensity non-uniformity, and relief of mass effect. A per-scan offset, a distance-to-tumor term, patient-level tests and patient-grouped cross-validation all leave such structure in place. In machine-learning terms the dose map offers the model a shortcut \citep{geirhos2020}, much as hospital or acquisition signals do for image classifiers \citep{zech2018,degrave2021}; in spatial statistics the problem is known as spatial confounding \citep{paciorek2010,hodges2010}. The FLAIR and volume results illustrate how convincing such associations can look: both had patient-level $\TxFlLjP$ and survived Holm correction.

\paragraph{Complementary controls and their power.} No single control caught every artifact. The borrowed-dose control exposed dose-shaped spatial structure in parenchymal FLAIR change that is shared across patients. It did not catch the class-B volume association, which is tied to each patient's own CSF boundaries; that association was exposed by restricting the analysis to voxels away from CSF and by the synthetic registration test. The mirror comparison matches geometry within the patient and scan, at a cost in power, because it compares two noisy voxels instead of one voxel against a scan-wide baseline. Anatomy-pattern subtraction can remove a real effect along with the artifact: with six features it had too little power to detect an effect of the conventional size, whereas the CSF-proximity version kept its power. We recommend that voxel-wise dose--response claims on brain MRI report (i) an audit of what the tissue classes contain, (ii) a borrowed-dose control, (iii) a geometry-matched within-patient comparison and a restriction away from CSF, and (iv) for every control that removes an association, its power for the claimed effect size, estimated by injecting a known effect. These checks do not depend on the model class and apply equally to linear slopes and deep networks. Volume-preserving perturbation controls have recently been proposed for radiomic and foundation-model features for similar reasons \citep{readii2026}.

\paragraph{Controls for deep networks.} A deep network given images and dose learned a dependence on its dose input that was statistically clear but carried no predictive value. Two checks commonly used in machine learning did not expose it. Adding dose did not improve held-out skill even when a real effect had been injected, so an unchanged skill says little about whether an effect exists. Attribution to the dose input responded to the shortcut and to a real effect alike. The two were separated by the same logic as in the voxel-wise analysis: a model that cannot see dose (the anatomy-only network) used as a negative control, together with an injected effect showing that the adjustment would have retained a real signal. Because the anatomy-only network absorbed part of the injected effect through its anatomical inputs, a flexible anatomy adjustment needs its own power check.

\paragraph{Interpretation of the ADC result.} In CFB-GBM, ADC in parenchymal tissue was the one association that survived the borrowed-dose control, and it was positive in most analysis specifications by the Wilcoxon test (\StSpecFrac{}, against \StSpecSign{} by the sign test). The other controls weakened it without settling the question. The mirror-pair estimate was about half the conventional one ($\TxMirPairs$ vs $\TxMirHead\adcunit$), but the difference was not significant and the mirror test had only moderate power. With rigid alignment, the mirror-pair slope was close to zero. A CSF-proximity adjustment that kept its power also halved the median slope, whereas linear depth and CSF covariates strengthened it. On CFB-GBM alone, the data were compatible with no effect, with a modest effect and with the conventional estimate.

The pre-specified SAILOR test was designed to decide between these possibilities, and it was null. Its power for an effect of the size of the CFB-GBM mirror estimate ($+37\adcunit$) was \SaPowThirtySeven{} if the effect builds up with the delivered dose, and \SaPowAfterRTThirtySeven{} if it is present only after the end of RT, so an MD increase of that size in parenchyma during or soon after RT is unlikely. SAILOR follow-ups were concentrated during and just after RT, however, and the CFB-GBM follow-ups were taken months later. SAILOR says little about an effect that appears only months after RT.

Two explanations remain: the CFB-GBM association was a further artifact that the controls attenuated but did not remove, or it is a late effect outside SAILOR's window. The cohorts also differ in other ways. SAILOR measures MD from DTI at \SI{3}{T} rather than ADC at \SI{1.5}{T}, may differ in tumor grade, and is small. Smaller effects and effects outside parenchyma are not excluded.

Published diffusion studies report dose-dependent increases in mean or radial diffusivity in normal-appearing white matter \citep{connor2016,chapman2012,hope2015}, and decreases have also been reported \citep{raschke2019,witzmann2024}. One of these studies \citep{hope2015} comes from the center that collected SAILOR and may share patients with it; our white-matter-subset statistic, which was negative and is not interpreted, does not reproduce its finding. The concave, low-dose-sensitive dose response suggested by the population model came from the older, frailer hypofractionated arm.

\paragraph{Identifiability of kinetics and fractionation.} With at most two follow-ups per patient (two in only \KinTwoFu{} of the \NadcPatients{} ADC patients), mostly within 9 months of RT, the time course is nearly flat over the sampled window, and between-patient variability is large. A static model predicts as well as a kinetic one even when the kinetic model is true, and the fitted rise time and persistent fraction reflect their priors. $\alpha/\beta$ is identified only through the contrast between schedules, and in observational data that contrast is confounded by patient selection. Dense sampling during and after RT would be needed to identify the kinetic model.

\paragraph{Limitations.} Images were analyzed at \SI{2}{mm}, and the $k$-means classes were not anatomical; a learned segmentation such as SynthSeg \citep{billot2023synthseg} at full resolution, with partial-volume fractions as covariates, would address the CSF-boundary problem more directly. The mirror comparison assumes approximate hemispheric symmetry, which midline shift, resection and asymmetric atrophy violate near the tumor; we mitigated this by masking the GTV with a margin. The synthetic registration test used one patient, and the population kinetic curve $K(t)$ is phenomenological. Temozolomide, steroid and bevacizumab exposure are not recorded per scan, and follow-up tumor masks were automatic, so infiltrative tumor in normal-appearing tissue cannot be excluded.

All CFB-GBM analyses were exploratory, and several controls were designed after the first results were seen; their role was to test the associations, and the one candidate they left was then assessed with a pre-specified protocol. The confirmatory cohort is small (\SaN{} patients), sampled mainly during and just after RT, and differs from CFB-GBM in scanner and diffusion measure. Its protocol was fingerprinted in our own records rather than deposited with a third party, and the analysis had minor deviations from it, none of which changes the decision (Appendix~\ref{app:deviations}). The distortion-corrected and FLAIR analyses listed in the protocol were not performed. Finally, the deep-learning experiment used one architecture, one random seed and one endpoint (FLAIR); it shows that a network can learn this shortcut and that the controls expose it, but not how often other architectures do.

\section{Conclusion}
Voxel-wise models of follow-up MRI after GBM radiotherapy, including a deep network, readily learn dose--response relationships that pass conventional tests. A small set of negative controls attributed most of them to artifacts at CSF boundaries, and the one candidate left, an ADC increase in parenchyma, did not replicate under a pre-specified protocol. Sparse follow-up could not identify the time course, and the confounded schedule contrast could not identify $\alpha/\beta$. We release the pipeline, the controls and the confirmatory protocol so that other learned dose--response relationships can be put through the same checks.

%==============================================================================
\section*{Data and Code Availability}
%==============================================================================
Data used in this publication were obtained from The Cancer Imaging Archive (TCIA) collection CFB-GBM, version 4 \citep{cfbgbm}, \url{https://doi.org/10.7937/V9PN-2F72}. PROTEAS is openly available from Zenodo \citep{proteas}. SAILOR \citep{sailor} is available through EBRAINS, \url{https://doi.org/10.25493/D948-J3P}, under a data-use agreement; it is not redistributed. All analysis code and the SAILOR protocol with its amendments and fingerprints are available at \url{https://github.com/shenoy4365/signal-from-shortcuts}.

%==============================================================================
\section*{Ethics Statement}
%==============================================================================
This study is a secondary analysis of de-identified data: publicly released data (CFB-GBM, TCIA, CC BY 4.0; PROTEAS, Zenodo, CC BY 4.0) and data accessed under a data-use agreement (SAILOR, EBRAINS). Ethics approval and patient consent were obtained by the original data providers. No identifiable information was accessed and no additional ethics review was sought.

%==============================================================================
\section*{Acknowledgments}
%==============================================================================
The authors thank the teams behind the CFB-GBM, PROTEAS and SAILOR collections for making their imaging, dose and clinical data available, and The Cancer Imaging Archive, Zenodo and EBRAINS for hosting them. This research received no specific external funding.

%==============================================================================
\section*{Author Contributions}
%==============================================================================
Arnav Shenoy conceptualized and designed the study, developed the methodology, built the image-processing and modeling pipeline, conducted the data analysis, provided visualization of the results, and took primary responsibility for writing, revising, and finalizing this paper. Ricky Savjani provided radiation-oncology guidance and critical review of the manuscript. All authors have read, reviewed, and agreed to the published version of the manuscript.

%==============================================================================
\section*{Conflict of Interest}
%==============================================================================
The authors declare no conflict of interest.

\bibliographystyle{unsrtnat}
\bibliography{refs}

\appendix
\section{Priors}\label{app:priors}
With $s_y$ the standard deviation of the bin means: $A_{\text{pop}}\sim\mathcal N(0,(2s_y)^2)$; $\sigma_A\sim\text{Half-}\mathcal N(0.5)$; $k_{\text{on}}\sim\text{LogNormal}(\log 0.15\,\mathrm{wk}^{-1},1)$; $r\sim\text{Beta}(1.5,3)$; $P\sim\text{Beta}(1.5,1.5)$; $\gamma\sim\text{LogNormal}(0,0.5)$; $\mathrm{ED}_{50}\sim\text{LogNormal}(\log 30\,\mathrm{Gy},1)$; $c_{ik}\sim\mathcal N(0,(2s_y)^2)$; $b_{\text{dist}}\sim\mathcal N(0,s_y^2)$; $\sigma\sim\text{Half-}\mathcal N(s_y)$; $\nu\sim\text{Gamma}(2,0.1)$; and, where $\alpha/\beta$ was estimated, $\alpha/\beta\sim\text{LogNormal}(\log 2.5\,\mathrm{Gy},0.5)$. The code also contains a class multiplier $(1+b\,\mathbb{1}[\text{class B}])$, $b\sim\mathcal N(0,1)$, on $A_i$ for fits that pool classes; all reported fits use one class, where it is either inactive (class P) or not separable from $A_{\text{pop}}$ (class B, not reported).

\section{Implementation details}\label{app:impl}
\paragraph{Segmentation.} Atropos used $k$-means initialization, an MRF weight of 0.2 and 5 iterations, with the GTV removed from the mask. When FLAIR was missing, a three-class T1Gd-only segmentation was used instead; this affected the baseline of \TxTonlyN{} patients (\TxTonlyScans{} follow-up scans; \TxTonlyAdcN{} of the patients, with \TxTonlyAdcScans{} follow-ups, in the ADC analysis), whose class labels therefore mean something slightly different.

\paragraph{Registration.} SyN used ANTsPy's \texttt{SyNOnly} transform with the Mattes mutual-information metric, iterations $(60,40,20)$ and otherwise default settings (flow $\sigma=3$ voxels, gradient step 0.2), on images scaled by their 99th percentile inside the brain mask. SyN used dense Mattes sampling, without random sampling of the metric. The rigid and affine registrations, which sample the metric at random points, used a fixed seed (1) on a single thread, and Atropos used its fixed internal seed. Recomputing each random step (tissue labels, SyN, mirror and SAILOR registration, PROTEAS preprocessing, MCMC) on the same platform gave bit-identical outputs. The confirmatory SAILOR run itself predates this change and used unseeded registrations; a seeded rerun is recorded as Amendment 7 of the protocol.

\paragraph{Voxel and bin criteria.} Voxels required a brain-mask fraction $\geq0.9$ after block averaging and a follow-up GTV fraction $\leq0.5$. Distance bands were 0--5, 5--10, 10--20, 20--30 and $>\SI{30}{mm}$. Bins required $\geq30$ voxels, and scans needed $\geq6$ bins for the patient-level slope tests (the kinetic model used all bins). If the FLAIR reference region had fewer than 2000 voxels, the 20\% lowest-dose voxels were used instead. Time since the end of RT assumed five fractions per week.

\paragraph{Sampling and cross-validation.} Main fits used NUTS with target acceptance 0.9, 800 warm-up and 800 draws in each of 2 chains (seed 0). Cross-validation fits used 500 warm-up and 500 draws in 1 chain and 400 posterior draws for prediction, with the per-scan offset re-estimated in held-out patients and the patient effect drawn from its population distribution. The held-out comparisons of patient-effect forms and of covariate models (Section~\ref{sec:res-var}) used 200 posterior draws and integrated the patient effect by 30-node Gauss--Hermite quadrature.

\paragraph{Permutation tests and bootstraps.} Sign-flip $p$-values are Monte Carlo estimates (20{,}000 flips for the conventional slopes, 200{,}000 for the mirror test, 2000 per specification). Confidence intervals of medians are patient bootstraps with 2000 resamples (4000 for the median of the primary ADC slope). The population-model bootstrap used \StBootB{} patient resamples.

\paragraph{Borrowed-dose control.} Partner dose maps were read on the patient's own \SI{2}{mm} grid without registration (axial extent cropped or padded), from the next three patients with a voxel table in identifier order (wrapping around at the end). In the voxel version, fits were unweighted voxel-level least squares; voxels also had to be below 85\% of the partner's prescription and $\geq\SI{10}{mm}$ from the partner's GTV, with $\geq300$ voxels and a range of at least 0.2 in the dose variable per scan. Per scan, slopes were averaged over the three partners and then combined per patient (voxel-weighted); inference used the median of these per-patient slopes and the Wilcoxon test. The mirror-pair version used the binned, count-weighted fits of the mirror comparison and the partner's $<\SI{85}{\percent}$ rule (no partner-GTV rule), shifted the partner dose map to align brain centroids, kept pairs whose own within-pair $\EQD$ difference was below \SI{5}{Gy}, and took partners from the next three of the 60 ADC patients.

\paragraph{Mirror comparison.} Two candidate mirror maps were computed (from T1Gd and from FLAIR) and the more symmetric was kept. Pairs were oriented so that the dose difference was non-negative, binned by that difference (width 0.05; $\geq30$ pairs per bin, $\geq4$ bins per scan) and fitted by weighted least squares without a distance term; both voxels required a valid ADC, and the dose difference had to span at least 0.1 per scan. The homolog of a class-P voxel could be class P or B; requiring both to be class P gave $\TxMirStrict$ ($p=\TxMirStrictP$). Adding a distance term (with joint bins of dose and distance-term difference, width 0.1, and $\geq6$ bins per scan) gave $\TxMirDist$ (95\% CI $\TxMirDistLo$ to \TxMirDistHi). Mirror power was estimated from 2000 resamples (seed 1) of null-centered patient slopes.

\paragraph{Anatomy-pattern model.} Scikit-learn \texttt{HistGradientBoostingRegressor} (up to 200 iterations with the library's default early stopping, random state 0; 31 leaves, learning rate 0.1, class as a categorical feature), trained on up to 20{,}000 voxels per patient (seed 1) with the outcome trimmed to its 0.5--99.5\% range. ``Depth'' is distance from the brain-mask surface, ``ventricles'' are CSF-class voxels $\geq\SI{20}{mm}$ deep, and ``height'' is the axial position relative to the patient's voxels $\geq\SI{10}{mm}$ from the GTV.

\paragraph{$\alpha/\beta$ profiles.} Ten grid points over 0.25--\SI{20}{Gy}, pooling classes P and B. For ADC the full covariate model was singular, so a reduced model was used (B-spline in dose with 3 degrees of freedom, log distance, linear time, age, class and schedule).

\paragraph{Synthetic Jacobian.} One patient at \SI{2}{mm}, additive noise SD 0.02, seven scenarios (those listed in Section~\ref{sec:controls}, $\pm15\%$ intensity, and a repeat with flow $\sigma=1.5$).

\paragraph{Software versions.} Python 3.12 with antspyx 0.6.3, jax 0.12.1, numpyro 0.22.0, nibabel 5.5.0, statsmodels 0.15.0, scikit-learn 1.9.1, lifelines 0.30.3, numpy 2.3.5, pandas 2.3.3, scipy 1.15.3, pyarrow 26.0.1, matplotlib 3.11.2, dipy 1.12.1 and torch 2.15.0 (\texttt{requirements-lock.txt} in the repository). The network was trained on an Apple-silicon computer with one random seed.

\section{Supplementary results}

\begin{figure}[H]
\centering
\IfFileExists{figures/figS_classes.pdf}{\includegraphics[width=\linewidth]{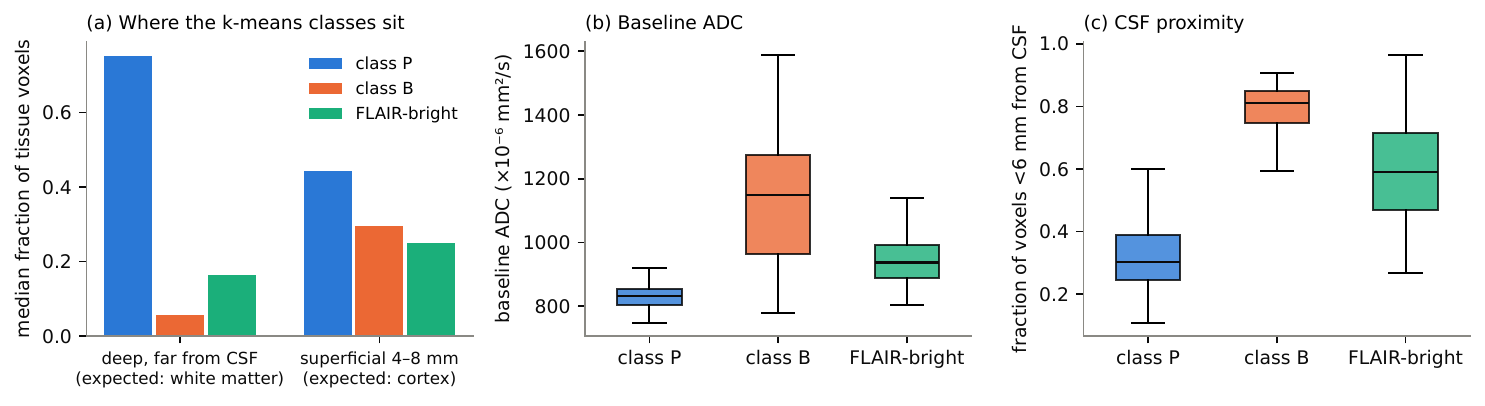}}{\tbd{figure pending}}
\caption{Tissue-class audit (\TxQCN{} patients with a four-class baseline segmentation; panel b: the \TxQCNadc{} of them with baseline ADC). (a) Median fraction of deep tissue far from CSF (expected white matter) and of the superficial ribbon (expected cortex) assigned to each $k$-means class. (b) Baseline ADC by class; real white matter has \emph{lower} ADC than gray matter. (c) Fraction of each class within \SI{6}{mm} of CSF. Class P is mostly deep parenchyma; class B is a CSF-boundary partial-volume class.}
\label{fig:classes}
\end{figure}

\begin{table}[H]
\centering\small
\begin{adjustbox}{max width=\linewidth}
\begin{tabular}{L{0.52\linewidth}L{0.44\linewidth}}
\toprule
Analysis & Result \\
\midrule
\multicolumn{2}{l}{\emph{FLAIR}}\\
Class P, borrowed dose (dose term only; with distance term) & \FLPplacebo{}; \FLPplaceboDist{} \\
Deep parenchyma, real dose vs borrowed dose & \FLdeepreal{} vs \FLdeepplacebo{} \\
Class B, $<\SI{6}{mm}$ from CSF & \FLBnear{} \\
Class B, $\geq\SI{6}{mm}$ from CSF & \FLBfar{} \\
Class B, CSF-proximity pattern removed & \FLBcsfadj{} \\
\quad same, injected $+0.05$ effect & \FLBcsfinj{} \\
\midrule
\multicolumn{2}{l}{\emph{$\log|J|$, class B}}\\
Real dose & \LJBreal{} \\
Borrowed dose (dose term only; with distance term) & \LJBplacebo{}; \LJBplaceboDist{} \\
$<\SI{6}{mm}$ from CSF; $\geq\SI{6}{mm}$ & \LJBnear{}; \LJBfar{} \\
One depth or ventricle-proximity covariate added & positive in \VolDepthAdj{} \\
Ventricular enlargement vs periventricular dose & \VolVentRho{}; adjusted for tumor volume and ventricular asymmetry, $p=\VolVentAdjP$ \\
\midrule
\multicolumn{2}{l}{\emph{$\log|J|$, class P}}\\
Real dose (control pipeline) & \LJPreal{} \\
Borrowed dose (dose term only; with distance term) & \LJPplacebo{}; \LJPplaceboDist{} \\
Deep parenchyma (classes P and B, $\geq\SI{15}{mm}$ deep, $\geq\SI{6}{mm}$ from CSF) & \LJdeep{} \\
Excluding scans with progression & \SlopeLJGMNoPD{} \\
Superficial class P, real vs borrowed dose & \LJSreal{} vs \LJSplacebo{} \\
\midrule
\multicolumn{2}{l}{\emph{Synthetic deformations (one patient; true vs recovered $\log|J|$)}}\\
Global 3\% linear expansion & \VolGlobalTruth{} vs \VolGlobalRec{} \\
Tissue next to enlarging ventricles & \VolVentTruth{} vs \VolVentRec{} \\
Intensity $+15\%$ / $-15\%$, no motion; noise only & \VolIntensUp{} / \VolIntensDown{}; \VolNullBlob{} \\
\bottomrule
\end{tabular}
\end{adjustbox}
\caption{Further negative-control results for FLAIR and local volume (deformably registered data, control pipeline). Values are per-patient median slopes (change at \SI{60}{Gy} $\EQD$) with Wilcoxon $p$ and, where given, the number of patients with a positive slope; the row excluding progression gives the mean with sign-flip $p$ (Table~\ref{tab:slopes}).}
\label{tab:controls-extra}
\end{table}

\begin{table}[H]
\centering\small
\begin{adjustbox}{max width=\linewidth}
\begin{tabular}{L{0.46\linewidth}L{0.50\linewidth}}
\toprule
Analysis & Result (\adcunit{} at \SI{60}{Gy} $\EQD$) \\
\midrule
\multicolumn{2}{l}{\emph{Conventional slope}}\\
Specification curve (\StSpecN{} specifications) & Wilcoxon $p<0.05$ in \StSpecFrac{}; sign test $p<0.05$ in \StSpecSign{} \\
Per-scan Spearman slopes & \StSpearman{} \\
Voxel-weighted, patients not on \SI{40.05}{Gy}/15 & \StArmStd{} \\
Equal-weight / rank-based, same patients & \StArmEqual{} / \StArmStdRank{} \\
\midrule
\multicolumn{2}{l}{\emph{Mirror comparison (mean, sign-flip $p$)}}\\
Conventional, mirror-pipeline voxels (SyN) & \MirHeadline{} \\
Mirror pairs (SyN) & \MirPairs{} \\
Difference (SyN) & \MirDiff{} \\
Rigid: conventional; mirror pairs; difference & \MirHeadRigid{}; \MirPairsRigid{}; \MirDiffRigid{} \\
Mirror pairs, 60/30 and 40.05/15 schedules & \MirArmStd{} and \MirArmHypo{} \\
Mirror pairs $\geq\SI{6}{mm}$ from CSF & \MirCSF{} \\
\quad same, classes P and B pooled & $p=\TxMirParCsfP$ (nominal; one of 15 variants) \\
Both voxels class P & $\TxMirStrict$ ($p=\TxMirStrictP$) \\
Mirror pairs, borrowed dose & \MirPlacebo{} \\
Power for $+50$ / conventional size ($t$-test) & \MirPowerFifty{} / \MirPowerHead{} (Wilcoxon: \MirPowerWil{}) \\
\midrule
\multicolumn{2}{l}{\emph{Anatomical adjustment (median, Wilcoxon $p$)}}\\
Ventricle and sulcal-CSF covariates & \VolDepthADC{} \\
Anatomy pattern removed: CSF-proximity features & \ADCPanatcsf{} \\
\quad geometry features & \ADCPanatgeom{} \\
\quad all six features & \ADCPanat{} \\
Injected $+50$, CSF-proximity adjustment & \ADCPcsfinj{} \\
Injected $+50$, six-feature adjustment & median recovery \ADCPanatrecov{}, $p=\ADCPanatinjp$ \\
\bottomrule
\end{tabular}
\end{adjustbox}
\caption{Further results for ADC in class P (CFB-GBM, deformably registered unless stated).}
\label{tab:adc-extra}
\end{table}

\begin{figure}[H]
\centering
\IfFileExists{figures/figS_jacobian.pdf}{\includegraphics[width=\linewidth]{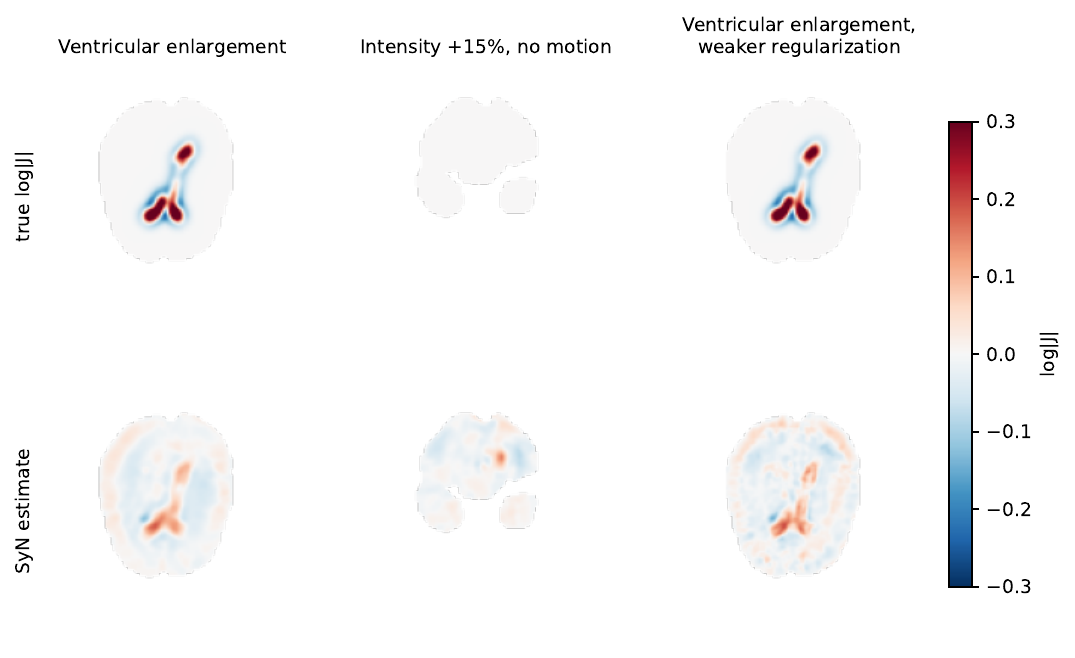}}{\tbd{figure pending}}
\caption{Synthetic validation of the deformable-registration Jacobian (one patient, \SI{2}{mm}, the registration settings used in the main analysis; color range $\pm0.3$ in $\log|J|$). Top: true $\log|J|$ of the synthetic deformation; bottom: $\log|J|$ recovered by SyN. Columns: ventricular enlargement (with compensating shrinkage of the surrounding tissue, blue ring); a $+15\%$ intensity change without deformation; ventricular enlargement with weaker regularization (flow $\sigma$ 1.5 instead of 3 voxels). The recovered field is smooth and attenuated, loses the shrinkage around the ventricles, and responds to a pure intensity change.}
\label{fig:jacobian}
\end{figure}

\begin{figure}[H]
\centering
\IfFileExists{figures/figS_design_times.png}{\includegraphics[width=0.85\linewidth]{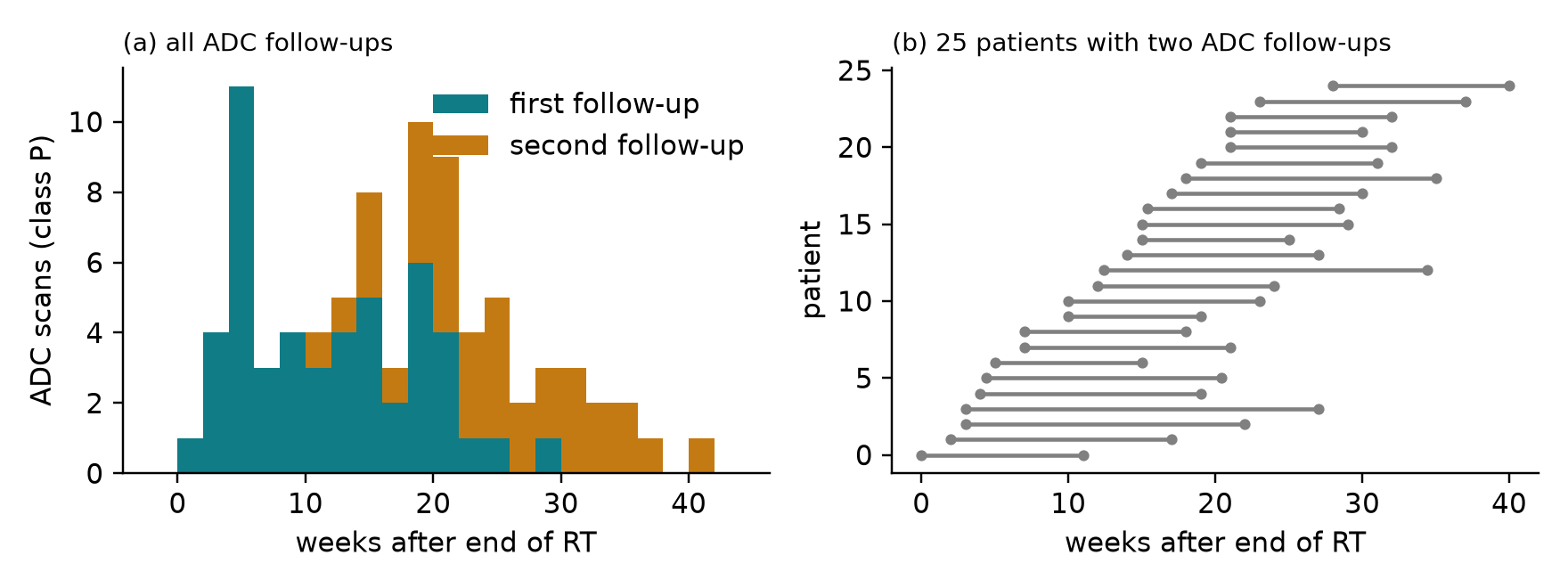}}{\tbd{figure pending}}
\caption{Timing of ADC follow-up scans (class P, deformably registered set). (a) First and second follow-ups after the end of RT. (b) The \KinTwoFu{} patients with two ADC follow-ups.}
\label{fig:design}
\end{figure}

\begin{table}[H]
\centering\small
\begin{adjustbox}{max width=\linewidth}
\IfFileExists{table2_params.tex}{\begin{tabular}{lcc}
\toprule
Parameter & ADC, class P (rigid) & ADC, class P (SyN) \\
\midrule
$A_{\text{pop}}$ (amplitude at 60 Gy, $K=1$) & 141 (94.1, 234) & 74.2 (45.2, 127) \\
$\gamma$ (dose exponent) & 0.60 (0.45, 0.78) & 0.70 (0.45, 1.01) \\
$k_{\text{on}}$ (wk$^{-1}$) & 0.082 (0.043, 0.141) & 0.088 (0.045, 0.165) \\
$k_{\text{off}}$ (wk$^{-1}$) & 0.022 (0.004, 0.063) & 0.026 (0.007, 0.071) \\
$P$ (persistent fraction) & 0.54 (0.13, 0.90) & 0.46 (0.09, 0.87) \\
$\sigma_A$ (patient SD, log scale) & 0.91 (0.72, 1.14) & 1.25 (1.00, 1.54) \\
$b_{\text{dist}}$ & -116 (-142, -88.6) & -73.6 (-96.1, -51) \\
$\nu$ (Student-$t$ df) & 3.2 (2.8, 3.7) & 3.0 (2.6, 3.4) \\
max $\hat R$ & 1.001 & 1.011 \\
\bottomrule
\end{tabular}
}{\tbd{table pending}}
\end{adjustbox}
\caption{Posterior medians (90\% credible intervals) of the power-law kinetic model for ADC in class P outside the target, $\alpha/\beta=\SI{2}{Gy}$. Reported for completeness only. The curvature $\gamma$ and the patient spread $\sigma_A$ are not robust (Section~\ref{sec:res-fragile}); in a refit, the posterior standard deviation of the effect at \SI{60}{Gy} was about \StCrIwidth{} times smaller than a patient bootstrap's; $k_{\text{off}}$ and $P$ are determined by their priors; $A_{\text{pop}}$ is the amplitude at \SI{60}{Gy} when $K(t)=1$, not the change at the scan times; and the effect was not confirmed by the geometry-matched comparison (Section~\ref{sec:res-mirror}) or by the confirmatory test (Section~\ref{sec:res-sailor}).}
\label{tab:params}
\end{table}

\begin{figure}[H]
\centering
\IfFileExists{figures/figS1_alpha_beta.png}{\includegraphics[width=0.49\linewidth]{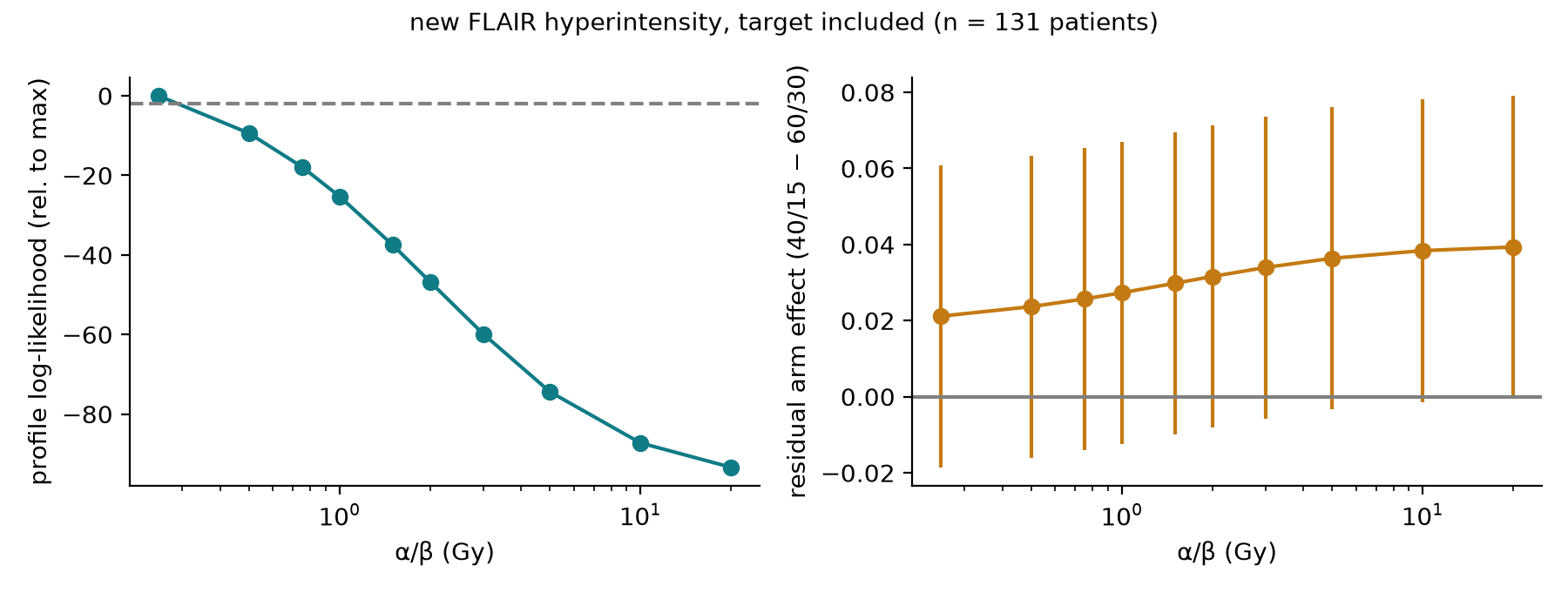}\hfill\includegraphics[width=0.49\linewidth]{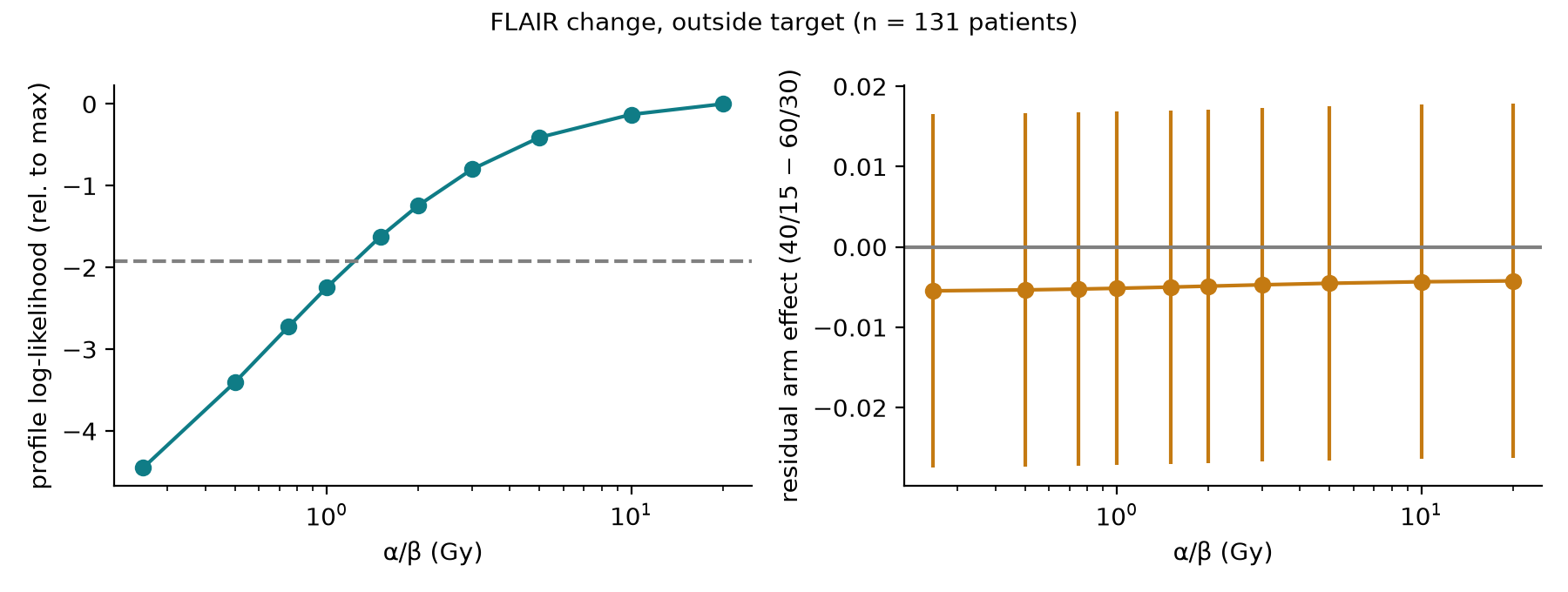}}{\tbd{figure pending}}
\caption{Profile likelihood of $\alpha/\beta$ (left of each panel) and residual schedule effect (right) for new FLAIR hyperintensity with the target region included (left) and for FLAIR outside the target (right); $n$ is the number of patients in the two main schedules with analyzable data.}
\label{fig:ab}
\end{figure}

\section{Confirmatory protocol: amendments and deviations}\label{app:deviations}
Amendments 1--6 were made before any dose correlation was computed. The deviations were found by comparing the code with the protocol after the confirmatory run; none changes the decision.

\begin{table}[H]
\centering\small
\begin{tabular}{L{0.08\linewidth}L{0.24\linewidth}L{0.60\linewidth}}
\toprule
& Timing & Change \\
\midrule
A1 & before outcome data were read & Scale of one unscaled dose map corrected. \\
A2 & before outcome data were read & Coding of the undocumented RANO labels; sessions required a matching MNI session (\SaDtiNoMni{} DTI sessions removed). \\
A3 & before dose correlations & Documented that the primary statistic leans negative on synthetic null data (no rule changed). \\
A4, A5 & QC stage & Two registration fixes: initialization, and empty MNI T1 files in one patient. \\
A6 & QC stage & Outcome of the dose-blind visual review: no scan excluded; a sensitivity analysis without the two reviewed scans added. \\
A7 & after the confirmatory run & Registration seed fixed for reproducibility; a seeded rerun reached the same decision. \\
\midrule
D1 & found after the run & The borrowed-dose control also required the donor dose to be $<\SI{85}{\percent}$ of the donor's prescription and $\geq\SI{10}{mm}$ from the donor's tumor; the protocol-literal version is also reported. \\
D2 & found after the run & The mirror condition of the decision rule was not implemented; it matters only for a positive primary result. \\
D3 & found after the run & One patient's resampled prescription (\SI{\SaOddPresc}{Gy}) fell just outside the code's band around \SI{60}{Gy}, so \SaOddFx{} fractions were assigned instead of 30; the corrected value is reported. \\
D4 & found after the run & The post-progression sensitivity analysis was computed for the \SaN{} primary patients instead of all \TxSaAfterPDN{}; the corrected value is reported. \\
\bottomrule
\end{tabular}
\caption{Amendments (A) and deviations (D) of the SAILOR analysis. Corrected values are in Table~\ref{tab:sailor-sens}.}
\label{tab:deviations}
\end{table}

\end{document}